\def\linenums{0}
\ifx\twocol\undefined
  \def\twocol{1}
\fi
\ifx\linenums\undefined
  \def\linenums{1}
\fi
\ifx\revision\undefined
  \def\revision{0}
\fi
\def\classopts{longbib,raggedbottom}
\if1\revision
  \edef\classopts{trackchanges,\classopts}
\fi
\if1\twocol
  \edef\classopts{twocolumn,\classopts}
\fi
\if1\linenums
  \edef\classopts{linenumbers,\classopts}
\fi
\expandafter\documentclass\expandafter[\classopts]{aastex701}
\usepackage{amsmath}

\defcitealias{Blender}{Blender Development Team 2026}
\defcitealias{BlenderManual}{Blender Documentation Team 2026}
\defcitealias{MATLAB}{The MathWorks Inc. 2023}
\defcitealias{ASTMG173}{ASTM International 2020}

\shorttitle{Small-Body Generation and Image Modeling}
\shortauthors{Mondini et al.}

\submitjournal{The Planetary Science Journal}
\usepackage{etoolbox}
\makeatletter
\patchcmd{\titleblock@produce}{\vskip6pt}{\vskip-4pt}{}{\errmessage{submitjournal spacing patch failed}}
\makeatother
\begin{document}

\title{Procedural Small-Body Generation and Camera-Driven Image Modeling}

\author[orcid=0009-0007-0243-7248,gname=Umberto,sname=Mondini]{Umberto Mondini}
\affiliation{Department of Aerospace Science and Technology, Politecnico di Milano, Via La Masa 34, 20156 Milano, Italy}
\email[show]{umberto.mondini@polimi.it}
\correspondingauthor{Umberto Mondini}

\author[orcid=0000-0003-3743-6302,gname=Paolo,sname=Panicucci]{Paolo Panicucci}
\affiliation{Department of Aerospace Science and Technology, Politecnico di Milano, Via La Masa 34, 20156 Milano, Italy}
\email{paolo.panicucci@polimi.it}

\author[orcid=0000-0001-5875-1083,gname=Oscar,sname=Fuentes-Mu\~{n}oz]{Oscar Fuentes-Mu\~{n}oz}
\affiliation{Department of Aerospace Science and Technology, Politecnico di Milano, Via La Masa 34, 20156 Milano, Italy}
\email{oscar.fuentes@polimi.it}

\author[orcid=0000-0002-5369-6887,gname=Francesco,sname=Topputo]{Francesco Topputo}
\affiliation{Department of Aerospace Science and Technology, Politecnico di Milano, Via La Masa 34, 20156 Milano, Italy}
\email{francesco.topputo@polimi.it}

\begin{abstract}

Small-body missions rely on their cameras for both science and navigation. Images may be
used to reconstruct the shape of the target, count its boulders, map its albedo, and estimate 
the position of the spacecraft. Before arrival, however, most
characteristics of the target are unknown. Ground-based observations may constrain its spin state, a
coarse shape, and its spectral type, but cannot resolve its surface. The unknown characteristics cannot be transferred from visited bodies either, since these differ
widely in shape, composition, and surface. Image-processing algorithms must therefore be designed and
tested before the surface is known. This work proposes a methodology to
generate synthetic images for validating these algorithms. Unlike real
images, they come with an exact ground truth, so the errors that would remain unknown in flight
can be measured. The methodology starts from the coarse shape model of the
target and adds the surface detail it lacks. This detail is consistent with observations of the target and its analogs. 
The surface is refined down to the finest scale
resolved at closest approach, so that the scene contains all the detail the camera can record
while remaining light enough to build and render.
Images are then rendered with physically based models of the surface reflectance and the camera. The procedural surface can be rebuilt many times, spanning the uncertain
parameters. The methodology is applied to the binary asteroid (65803) Didymos and Dimorphos and to (99942) Apophis, as observed by the Hera Milani and RAMSES Farinella CubeSats, respectively.

\end{abstract}
 

\section{Introduction} \label{sec:introduction}

Missions to small bodies rely heavily on imaging, for science as well as for navigation. 
For science, stereophotoclinometry reconstructs the shape of the target from the
local slopes it recovers in the shading of the surface \citep{Gaskell2008}. Boulders are counted to
derive their size-frequency distribution (SFD). Disk-resolved images are inverted through a
photometric model into albedo maps. Each of these reads a different property of the surface, its
detail, its boulders, or its brightness. For navigation, the same images may be used to solve the
orbit determination problem, which estimates the position of the spacecraft relative to the
target.

However, until a spacecraft arrives, the surface of its target remains largely unknown. Ground-based observations may constrain the rotation, the overall shape, the albedo, and the composition of an asteroid, but only with large uncertainties and without any detail of its surface. Indirect inferences about the surface
can also be misleading. For example, the thermal inertia of (101955) Bennu suggested a surface of fine particles, whereas
OSIRIS-REx found it covered in boulders \citep{DellaGiustina2019}. Asteroids already visited by
spacecraft are not reliable templates either, since their boulder populations differ widely
\citep{Pajola2024}.

This uncertainty affects the algorithms that process images. They are designed and tuned
before arrival, without any real image of the surface they will process. Their design therefore
rests on assumptions about the surface, such as its roughness, its boulder density, or its
reflectance. If these assumptions do not hold for the actual target, the algorithms may fail. Such
failures are hard to detect in flight, since what the algorithms measure is precisely what is
unknown. In navigation, an error in the processing of an image propagates into
the estimated position of the spacecraft, and from there into its trajectory.

Synthetic images offer a way to test these algorithms before flight. They are rendered from a
scene, a three-dimensional model of the body with its surface and its boulders. In such a scene,
everything is known, from the slope of every facet to the size of every boulder and the albedo of
every point, so the products extracted from the images can be compared with the truth they are
meant to recover. This comparison is meaningful only if the scene resembles the surface the camera
will actually observe. Therefore, the modeling effort must match the finest detail the camera
can resolve, such as the surface roughness or the boulders. Without this detail, the images are
smoother than the real ones, and algorithms such as feature tracking or boulder counting cannot be
tested reliably. In contrast, generating detail finer than the camera can resolve only increases the memory footprint of the scene and its rendering time.
In addition to the detail requirement, the brightness of the scene must follow a photometric model fitted to the
target or to an analog. Without such a model, the reflectance is arbitrary and introduces systematic errors in the slopes recovered from the shading, the albedo maps, and the centroid of the body used for navigation. The noise and the saturation of the detector also affect the algorithms, and both depend on the number of electrons collected by each pixel. The radiance that reaches the camera must therefore be converted into the digital numbers of the detector. Finally, since the
assumptions about the surface may not hold, the scene must be easy to generate again with different
parameters, such as the roughness, the boulder density, or the photometric terms. The algorithms
can then be tested on the range of surfaces the target could plausibly have.

Meeting these requirements is not straightforward. The detail missing from the coarse shape model
must be generated at every scale down to the resolution of the camera. Representing all of this
detail in the mesh would require a very large number of faces, which makes the scene heavy to build
and render. The arrangement of
the boulders raises a second difficulty. Boulders on asteroid surfaces are often in contact with
one another \citep[e.g.,][]{Barnouin2024}, and the generated boulders must reproduce these
contacts. Neighboring boulders must therefore touch without their meshes intersecting, since such
intersections are not physical and produce artifacts in the images.

This work presents a methodology that builds synthetic scenes meeting these requirements, starting
from the coarse shape model of the target.
The construction is driven by the camera that will observe it. Its closest imaging distance sets the resolution
of the surface model, so that the scene contains all the detail the camera can resolve while
remaining light enough to build and render. The boulders are generated in contact with one another, as they are observed on
asteroid surfaces. The scenes are then rendered on the GPU with a photometric model fitted to the
target or to an analog, and a model of the camera converts the rendered brightness into
the signal of its detector. Each frame comes with its ground truth, and a scene can be
built in a few minutes and rendered in under half a second per frame.

The methodology is applied to two upcoming missions to near-Earth asteroids, through the CubeSats
they will release. The Hera mission of the European Space Agency (ESA) will rendezvous with the
binary asteroid (65803) Didymos and its companion Dimorphos \citep{Michel2022}, and the ESA RAMSES
mission with (99942) Apophis two months before its close approach to Earth on 2029 April 13
\citep{Kueppers2023}. Didymos and Dimorphos are generated for the navigation camera of Milani, one of the two
CubeSats of Hera, whose images will serve both its navigation and the characterization of the two
bodies \citep{Ferrari2026}. DART imaged part of the surface of both bodies, where
their boulders were counted \citep{Pajola2024}, so this case compares the generated scenes with observations. Apophis is
generated for the camera of Farinella, one of the two CubeSats of RAMSES. Its surface has never
been resolved, so the scene is a prediction built from ground-based observations and from an
analog. This case is also the first practical application of the methodology. Specifically, NeuralCOB, the nominal centroiding
algorithm of Farinella, is a neural network developed on synthetic images \citep{Mondini2026}. The most realistic of these images, on which the robustness of the network was assessed, were
generated with the methodology presented in this work.

The paper is organized as follows. Section~\ref{sec:related_work} reviews existing approaches to the synthetic imaging of small
bodies. Section~\ref{sec:methodology} describes the generation of the scene, and
Section~\ref{sec:rendering} the rendering of its images. Section~\ref{sec:case_studies} presents
the two case studies, and Section~\ref{sec:conclusions} summarizes the results and their
implications.
 \section{Related Work} \label{sec:related_work}

Synthetic images of small bodies come from two families of tools, image simulators that render a
given scene and procedural generators that add surface detail to a shape model. Both have supported
the design and testing of image processing, for science as well as for navigation. For example,
before OSIRIS-REx reached Bennu, stereophotoclinometry was validated on images of a synthetic asteroid,
built on the radar shape model with boulders and craters drawn from power-law size distributions
\citep{Weirich2022}. On the navigation side, the
centroiding algorithm of Milani was designed on images rendered in Blender \citep{Pugliatti2023}.

Image simulators focus on rendering the scene, from the reflectance of the surface to the response
of the camera. PANGU \citep{Parkes2010}, developed for ESA, and SurRender \citep{Lebreton2021}, developed by
Airbus, are mature simulators for vision-based navigation, neither of which is open source. PANGU
renders asteroids with the Hapke reflectance model and dynamic shadows, and adds craters and fractal
boulders drawn from size distributions defined by the user. SurRender samples its rays from the
point spread function of the camera, which keeps the image radiometrically accurate, supports the
Hapke model, and can add procedural detail such as rocks scattered at random over the terrain.

Open alternatives build on general-purpose rendering software. Most rely on Cycles, the path tracer
of Blender \citepalias{Blender}, which simulates the light transport accurately. SISPO \citep{Pajusalu2022} models craters, rocks, and sand as height maps that
displace the terrain. \citet{Villa2023} rendered small bodies in Cycles with the Hapke model
written as a custom shader. CORTO \citep{Pugliatti2023CORTO} adds a model of camera noise and
generates labels such as segmentation masks and depth maps.

\citet{Villa2023} also rendered a rubble-pile asteroid with Unreal Engine 5, a game engine that
balances rendering speed against physical accuracy by approximating the light transport.

Procedural generators focus on the surface itself. AstroGen \citep{Li2022} synthesizes detailed
asteroid shapes from a coarse constraint shape, such as that of Didymos, and adds craters drawn from
size-frequency distributions. MONET \citep{Buonagura2024} applies roughness, craters, and boulders
to any shape model, and morphs between shape models to span the envelope of known bodies, which
gives the variety that robustness tests and training sets require.

Both families of tools, however, leave four aspects open when the scene must represent a specific
target observed by a specific camera.

First, these tools add detail to the shape model, in its geometry or in its textures. PANGU,
SurRender, and Unreal Engine 5 select at run time how much of this detail to render at a given distance, but none provides a criterion for how much detail to
generate, and in which form, for the camera that will observe the scene. Too little detail leaves
the images without the surface features that the algorithms rely on, while too much makes the scene heavy to build and render with
detail the camera cannot resolve.

Second, each boulder is placed independently of the others, as a
displacement of the terrain in SISPO, spread evenly over the surface in PANGU, or at random
positions and orientations in SurRender and MONET. Therefore, contacts between neighbors are not
modeled, and where boulders placed as separate meshes meet, they may intersect.

Third, in the open tools the brightness of the image is not linked to the signal of the
detector. Each pixel collects a number of electrons that depends on the distance of the target from
the Sun, on the albedo of the target, and on the optics and the exposure time of the camera, and
its noise follows from that number. Noise applied as a filter to an image in
arbitrary units, as in CORTO, is not tied to this number. The signal-to-noise ratio of the image may
then differ from that of the real camera, which affects the performance of the algorithms.
The color of the image is not derived from the spectra either. Each channel of a camera weighs the
light by the spectrum of the Sun, the reflectance spectrum of the target, and its own quantum
efficiency, whereas the noise model of CORTO applies to grayscale images only, and SISPO models a monochrome sensor by averaging the three
channels of the render.

Fourth, detailed scenes are expensive to build and render. Detail represented entirely as geometry,
for example when elevation models are converted into meshes, quickly saturates the memory. A
reflectance model that Cycles does not include, such as the Hapke model, has so far been written as
a custom shader in the Open Shading Language. Such a shader runs only on the CPU, which slows down
the rendering.

This work aims to overcome these limitations. Section~\ref{sec:methodology} addresses the first
two aspects, and Section~\ref{sec:rendering} the last two. The rendering also builds on Blender,
but implements the Hapke model as a native material of Cycles, which runs on the GPU.

 \section{Scene Generation} \label{sec:methodology}

This section describes how the detail missing from the coarse shape model is generated, so that the
scene reproduces the surface down to the finest scale the camera will resolve, while remaining light
enough to build and render.
The form in which this detail is represented depends on its scale. Detail at the scales the camera resolves
produces a pattern of brightness that varies from pixel to pixel, so it must be represented
explicitly, in the mesh or in a normal map. Detail finer than a pixel is not resolved, but it
still darkens the surface through the shadows it casts, an effect that a photometric model can
reproduce statistically, without any geometry. Each scale can therefore be assigned the
representation that reproduces its effect on the image at the lowest cost in memory and rendering
time.

\begin{figure*}[ht!]
\centering
\includegraphics[width=\textwidth]{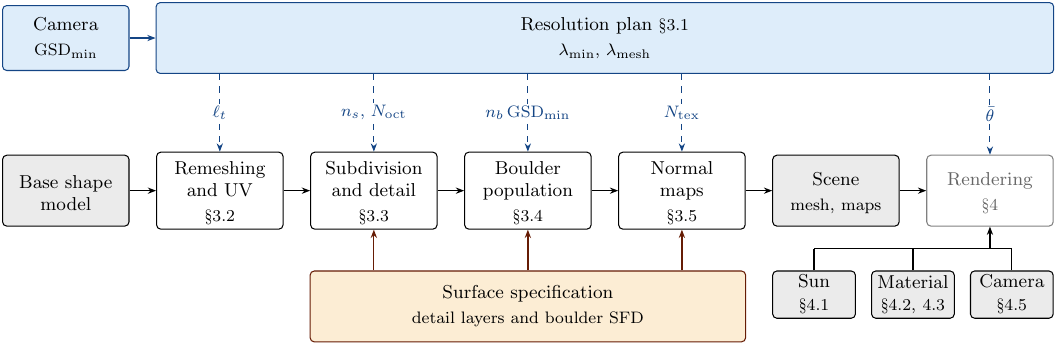}
\caption{Overview of the scene generation.
\label{fig:pipeline}}
\end{figure*}

This criterion organizes the generation of the scene, which proceeds in five steps
(Figure~\ref{fig:pipeline}). A resolution plan first sets
the finest scale worth generating from the camera and the trajectory. It then assigns every scale to one of the three representations adopted in this work, the mesh, a normal map, or the macroscopic roughness of the photometric model
(Section~\ref{subsec:resolution_planning}). The coarse shape model of the target, called the base shape in the following, is then
remeshed to a uniform triangle
size and given a UV parameterization, so that the mesh and the maps can be refined consistently
(Section~\ref{subsec:base_shape}). The surface geometry is built by subdividing the mesh to the
level set by the plan and displacing it with fractal noise (Section~\ref{subsec:surface_geometry}).
The boulders are then generated in contact with one another (Section~\ref{subsec:boulders}). Finally, the detail below the resolution of the mesh is baked into
normal maps for the surface and the boulders (Section~\ref{subsec:texture_maps}).

\subsection{Camera-Driven Resolution Planning} \label{subsec:resolution_planning}

Two choices set both the cost of the scene and the content of the images: the finest scale to
generate, and the representation assigned to each scale. Together, these choices form the resolution
plan. The detail is described by its spatial wavelength, the horizontal length over which
its height varies, so that each scale corresponds to a wavelength. Note that, in this section, wavelengths and bands
refer to spatial scales on the surface, not to the light considered in
Section~\ref{subsec:spectral_model}. The camera first fixes the
finest wavelength worth generating explicitly, called the resolution limit
(Section~\ref{subsubsec:camera_floor}). All wavelengths are then split into three
contiguous bands. The longest wavelengths are assigned to the mesh, the intermediate ones down to
the resolution limit to a normal map, and those below it to the macroscopic roughness of the
photometric model (Section~\ref{subsubsec:three_bands}). The total roughness of the
surface is then divided among the three representations, so that no detail is represented twice
(Section~\ref{subsubsec:slope_budget}).

\subsubsection{Resolution Limit} \label{subsubsec:camera_floor}

Detail is worth generating explicitly only down to the scale the camera can record. This scale is expressed
through the ground sample distance (GSD) at the closest approach,
\begin{equation}
\mathrm{GSD}_{\min} = \frac{\mu_{\mathrm{px}} \, (r_{\min} - R_{\max})}{f} ,
\label{eq:gsd}
\end{equation}
where $\mu_{\mathrm{px}}$ is the pixel pitch, $f$ the focal length, $r_{\min}$ the closest range
from the center of mass (CoM), and $R_{\max}$ the largest distance from the CoM to the surface of
the base shape. The CoM is assumed to coincide with the center of figure of the base shape, which implies a uniform density. As the rotation state of the body may not be known when the scene is
built, the GSD is computed conservatively, for the point of the surface farthest from the CoM seen from the closest
range. Every other point of the surface is observed at a coarser GSD, so a scene sized for
$\mathrm{GSD}_{\min}$ holds enough detail everywhere.

As per the Nyquist limit, the camera cannot record a spatial wavelength shorter than two pixels. Finer content is
not resolved, but folded into spurious coarser patterns. The blur of the optics and the averaging of
the light over each pixel further reduce the contrast of the spatial wavelengths near this limit
(Section~\ref{subsec:camera_model}). The finest wavelength generated explicitly, the resolution limit, is
therefore
\begin{equation}
\lambda_{\min} = n_{\min} \, \mathrm{GSD}_{\min} , \qquad n_{\min} \geq 2 ,
\label{eq:lambda_min}
\end{equation}
where $n_{\min} = 2$, the Nyquist limit itself, is used in this work. A larger value would reduce
the cost of the scene, but would omit spatial wavelengths that still appear in the images. The blur
of the optics and the averaging over each pixel only attenuate these wavelengths, without removing
them. Detail finer than $\lambda_{\min}$ is not
generated, and its effect on the brightness is represented statistically by the photometric model.

\subsubsection{Mesh, Normal Map, and Macroscopic Roughness} \label{subsubsec:three_bands}

The detail above $\lambda_{\min}$ could all be represented by the mesh, but the mesh is the most
expensive representation. A mesh needs about $n_\lambda$ vertices per wavelength to resolve
$\lambda$, so its edge length must be $\ell = \lambda / n_\lambda$. The choice of $n_\lambda$ is a
trade-off. Two vertices, the Nyquist limit, are the minimum, but they reduce a rounded bump to a
sharp ridge, whereas more vertices preserve its shape at a higher cost. This work uses
$n_\lambda = 4$. With near-equilateral triangles of
area $\sqrt{3} \, \ell^2 / 4$, the number of faces needed to cover a surface of area $A$ grows as
\begin{equation}
N_{\mathrm{faces}} \simeq \frac{4 A}{\sqrt{3} \, \ell^2} = \frac{4 n_\lambda^2 A}{\sqrt{3} \, \lambda^2} .
\label{eq:face_count}
\end{equation}
Halving the finest wavelength quadruples the face count, and resolving the whole body down to
$\lambda_{\min}$ at close range produces meshes too large to build or render (Table~\ref{tab:subdivision}).

To overcome this limitation, this work uses normal maps. On a mesh, the shading normal is defined
at the vertices or on the faces, so it varies only at the resolution of the mesh. A normal map
instead stores a perturbation of the normal in an image laid over the surface, whose texels, the
pixels of the map, can be much smaller than the triangles. The map therefore reproduces how detail
finer than the mesh is shaded, at a far lower cost than the vertices this detail would require, but
not its geometry. This saving comes at a price. The detail of a normal map never alters the
silhouette of the body and casts no shadows, so it cannot replace the whole mesh. This limitation sets how much of the detail the
map can take over from the mesh.

Detail finer than $\lambda_{\min}$ is not visible as individual features, but it changes how the
surface reflects light. Its facets cast
shadows on one another and hide one another from the camera, which darkens the surface and changes
how its brightness varies with phase angle. Photometric models can capture this behavior statistically, without any
geometry. This work uses the Hapke model, in which the macroscopic roughness $\bar{\theta}$ is
the mean slope angle of the unresolved facets \citep{Hapke1984}. The model is
described in Section~\ref{subsec:photometric_model}.

The three representations therefore cover three contiguous bands of wavelengths, and the plan
assigns every band to exactly one of them,
\begin{equation}
\left\{
\begin{aligned}
&\text{mesh:} && \lambda \geq \lambda_{\mathrm{mesh}} , \\
&\text{normal map:} && \lambda_{\min} \leq \lambda < \lambda_{\mathrm{mesh}} , \\
&\text{macroscopic roughness:} && \lambda < \lambda_{\min} .
\end{aligned}
\right.
\label{eq:bands}
\end{equation}
where $\lambda_{\mathrm{mesh}}$ is the transition from the mesh to the normal map, set in
Section~\ref{subsubsec:band_limits}.

\subsubsection{Band Limits} \label{subsubsec:band_limits}

The transition is set at a multiple of the ground sample distance,
$\lambda_{\mathrm{mesh}} = n_{\mathrm{mesh}} \, \mathrm{GSD}_{\min}$, chosen to balance the cost of
the mesh against the shadows the map omits. The base mesh is refined by Loop
subdivision \citep{Loop1987}. Each application of the scheme, called a level, splits every triangle
into four and halves the edge length (Section~\ref{subsec:surface_geometry}). The subdivision level
$n_s$, the number of levels applied, is therefore
\begin{equation}
n_s = \mathrm{round}\left[ \log_2 \left( \frac{n_\lambda \, \ell_{95}}{\lambda_{\mathrm{mesh}}} \right) \right] ,
\label{eq:subdiv_level}
\end{equation}
where $\ell_{95}$ is the 95th percentile of the edge length of the base mesh.

The transition $\lambda_{\mathrm{mesh}}$ sets the face count of the scene. Table~\ref{tab:subdivision}
shows this count for
the Apophis scene of Section~\ref{subsec:apophis}, observed from a closest range of 1~km with
$\mathrm{GSD}_{\min} = 0.21$~m~px$^{-1}$ and $n_\lambda = 4$ vertices per wavelength. The third
column gives the finest wavelength the mesh holds, equal to $n_\lambda \, \ell_{95} / 2^{n_s}$. The sizes
refer to the surface mesh alone, without any boulder. Refining the mesh down to the resolution limit,
$\lambda_{\mathrm{mesh}} = \lambda_{\min} = 0.42$~m, would require $n_s = 7$ and about
$1.3 \times 10^8$ faces. With the transition at $\lambda_{\mathrm{mesh}} = 1.48$~m, the mesh stops at
$n_s = 5$, with one sixteenth of the faces, and the normal map represents the detail from there down
to the resolution limit.

\begin{deluxetable}{ccccc}[ht!]
\setlength{\tabcolsep}{11pt}
\tablecaption{Mesh cost for the Apophis scene. \label{tab:subdivision}}
\tablehead{
\colhead{$n_s$} & \colhead{$\ell_{95} / 2^{n_s}$} & \colhead{$n_\lambda \, \ell_{95} / 2^{n_s}$} &
\colhead{$N_{\mathrm{faces}}$} & \colhead{OBJ} \\
 & (m) & (m, px) & ($10^{6}$) & (GB)
}
\startdata
4 & 0.74 & 2.98, 14.1 & 2.1 & 0.15 \\
\textbf{5} & \textbf{0.37} & \textbf{1.49, 7.1} & \textbf{8.3} & \textbf{0.61} \\
6 & 0.19 & 0.74, 3.5 & 33 & 2.4 \\
7 & 0.09 & 0.37, 1.8 & 133 & 9.8 \\
\enddata
\end{deluxetable}

\begin{figure}[ht!]
\centering
\includegraphics[width=\columnwidth]{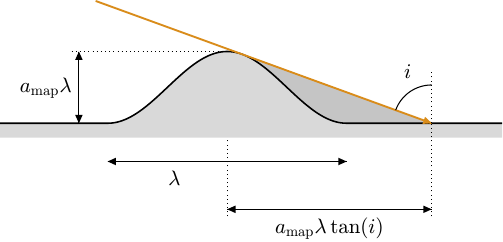}
\caption{Shadow cast by a surface feature, with enlarged height to improve the visibility of the drawing.
\label{fig:shadow_geometry}}
\end{figure}

Moving the transition toward longer wavelengths would further reduce the face count, but it would
also assign larger features to the normal map, whose detail casts no shadows. The shadows of these
features would then be missing from the images. A feature of wavelength $\lambda$ in the normal map has an RMS
height $a_{\mathrm{map}} \lambda$, so at solar incidence $i$ its shadows are of order
$a_{\mathrm{map}} \lambda \tan(i)$ (Figure~\ref{fig:shadow_geometry}). The ratio $a_{\mathrm{map}}$ is computed for each scene as
the RMS height that the first octave of the map adds to the regolith layer, divided by the wavelength
of this octave (Section~\ref{subsubsec:fractal_detail}). It is about 0.05 in all the scenes of this
work. The ratio stays well below 1 because the RMS height of
the regolith layer is 0.02 times its longest wavelength, and the layer is self-affine with a Hurst
exponent close to 1, so the ratio grows only slowly toward finer scales. A wavelength
$\lambda = \lambda_{\mathrm{mesh}}$ of $n_{\mathrm{mesh}} = 7$ pixels therefore casts shadows of
order 1~px at $i \approx 70^{\circ}$.
Finer detail casts shorter shadows, so up to this incidence the shadows the map omits are of
subpixel order. Table~\ref{tab:plan_parameters} lists the parameters of the plan.

\subsubsection{Roughness Budget} \label{subsubsec:slope_budget}

The macroscopic roughness $\bar{\theta}$ represents the detail at wavelengths below
$\lambda_{\min}$. The value of $\bar{\theta}$, however, cannot be taken directly from the literature,
since published values and the synthetic scene divide the roughness differently.

In the literature, $\bar{\theta}$ is fitted to disk-resolved images of the target.
Since $\bar{\theta}$ describes the roughness at all scales from a few particle diameters up to the
resolution of the observation \citep{Hapke1984}, the fitted value depends on what the fit resolves. To fit the model, the
incidence and emission angles of each pixel are computed on a shape model. A feature smaller than its
facets, such as a tilted rock face, is not in the shape model, so its orientation is not accounted for
in the computed angles \citep{Golish2021}. The fit attributes the brightness variations caused by these features to
$\bar{\theta}$, which therefore contains the slopes of every scale below the shape model, even when
the image pixels are smaller than its facets.

\begin{figure}[ht!]
\centering
\includegraphics[width=\columnwidth]{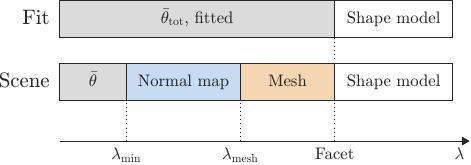}
\caption{Spatial scales of the fitted roughness and of the scene.
\label{fig:slope_budget}}
\end{figure}

In the scene modeled in this work, the shape model is refined with explicit detail down to
$\lambda_{\min}$, in the mesh and in the normal maps, and only the scales below $\lambda_{\min}$ are
left to $\bar{\theta}$ (Figure~\ref{fig:slope_budget}). Applying the fitted value on top
of the explicit detail would count the same slopes more than once. As a result, the surface would
appear rougher than intended. The value fitted in the literature is therefore treated as the
total roughness $\bar{\theta}_{\mathrm{tot}}$ of the surface, which the scene divides among the
mesh, the normal maps, and the residual $\bar{\theta}$.

The Hapke model assumes a Gaussian distribution of facet slopes, for which the mean squared tilt of
the facet normals, approximated to second order in $\bar{\theta}$, is
$\langle \tan^2 \theta \rangle = \pi \tan^2(\bar{\theta})$ \citep{Hapke1984}. The tilt of a facet is set by the gradient of the height,
$\tan \theta = |\nabla h|$. The height of the surface is the sum of the detail
of the three representations. Since these are independent, the mean squared gradient of the surface
is the sum of their mean squared gradients. The total roughness is therefore split as
\begin{equation}
\tan^2(\bar{\theta}_{\mathrm{tot}}) = \tan^2(\bar{\theta}_{\mathrm{mesh}})
+ \tan^2(\bar{\theta}_{\mathrm{map}}) + \tan^2(\bar{\theta}) ,
\label{eq:slope_budget}
\end{equation}
where $\bar{\theta}_{\mathrm{mesh}}$ and $\bar{\theta}_{\mathrm{map}}$ are defined in the same way as
$\bar{\theta}$, from the tilt of the displaced mesh relative to the subdivided mesh and from the tilt
of the normal map relative to the mesh. The photometric model receives the residual
$\bar{\theta}$.

The scene also includes boulders, generated as separate meshes on the surface
(Section~\ref{subsec:boulders}). Their slopes are left out of the split, for two reasons. First, they are the largest features of the
surface, whereas the fitted roughness is hypothesized to be dominated by the smallest scales at which
shadows exist \citep{ShepardCampbell1998}, where the slopes are steepest. Second, they cover only part of the surface, so their slopes do not
follow the Gaussian distribution that the split assumes, and adding them to
Equation~\eqref{eq:slope_budget} as if they did would overstate their share of the roughness. Since a boulder is itself a mesh
with its own normal map, the same reasoning could be applied to each boulder, given a total
roughness for the rock. In this work, the boulders share the residual $\bar{\theta}$ of the surface.

\begin{deluxetable}{clc}[ht!]
\tablecaption{Parameters of the resolution plan. \label{tab:plan_parameters}}
\tablehead{
\colhead{Symbol} & \colhead{Description} & \colhead{Value}
}
\startdata
$n_{\min}$ & Resolution limit (px) & 2 \\
$n_{\mathrm{mesh}}$ & Mesh transition (px) & 7 \\
$n_\lambda$ & Samples per wavelength & 4 \\
$n_{\mathrm{tex}}$ & Texel size (px) & 0.45 \\
$n_b$ & Narrowest boulder (px) & 5 \\
\enddata
\end{deluxetable}

\subsection{Base Shape Preparation} \label{subsec:base_shape}

The base shape is the starting point of the scene. It must be refined to represent the detail
down to the resolution limit, in the mesh and in the normal maps
(Section~\ref{subsec:resolution_planning}). Its mesh, however, reflects how the model
was built and simplified, and lacks two properties that the refinement needs. The triangles
should be close in size, since the subdivision level is
set by the coarsest part of the mesh. The surface also needs a UV parameterization, which assigns to
every point of the surface a position $(u, v)$ in the image of a normal map.

\subsubsection{Isotropic Remeshing} \label{subsubsec:remeshing}

Shape models of small bodies are often tessellated unevenly, with triangles of varying size and
shape. Each subdivision level halves every edge, so the relative spread of the edge lengths of the
base mesh is propagated to every level. The subdivision level $n_s$
(Equation~\eqref{eq:subdiv_level}) is set by $\ell_{95}$, so that the coarsest part of the mesh
reaches the edge length required by the resolution plan, while the rest of the body is refined more finely than needed. The spread is measured as $s = \ell_{95} / \bar{\ell}$, where
$\bar{\ell}$ is the mean edge length. Isotropic remeshing reduces it by replacing the triangles with
near-equilateral triangles of nearly uniform size, so that the mesh samples the surface equally
everywhere and in every direction. The remeshing is optional, since the methodology accepts any
closed triangle mesh, but it lowers the cost of the scene at the same resolution.

The remeshing is adapted from the incremental scheme of \citet{Botsch2004}, selected because it
produces uniform triangles while keeping every vertex on the original surface, so that the shape of
the body is preserved.

\begin{figure}[ht!]
\centering
\includegraphics[width=\columnwidth]{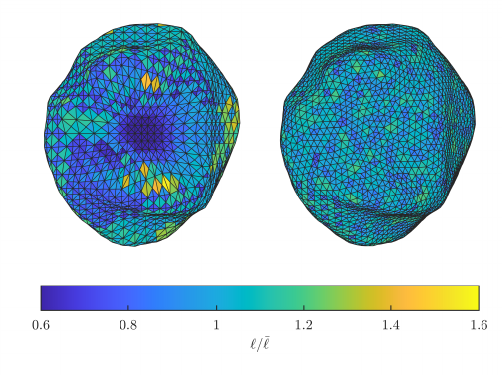}
\caption{Apophis base shape before (left) and after (right) isotropic remeshing.
\label{fig:remeshing}}
\end{figure}

The remeshing also sets a new face count $N_0$ of the base mesh, chosen so that an integer number
of levels brings $\ell_{95}$ exactly to the target edge length
$\ell_t = \lambda_{\mathrm{mesh}} / n_\lambda$. For a given $\ell_t$, the face count of the
subdivided mesh grows as $s^2$. For the Apophis base shape, remeshing lowers $s$ from 1.45 to 1.18, which reduces the face count of the
scene by a factor of about 1.5. Figure~\ref{fig:remeshing} shows the two meshes, with each face
colored by its edge length relative to the mean edge length of its mesh, $\ell / \bar{\ell}$.

\subsubsection{UV Parameterization} \label{subsubsec:uv_parameterization}

A closed surface cannot be flattened onto a plane without cuts. Even a patch of the surface,
although made of planar triangles, cannot be flattened where it is curved in two directions, as on a
bump or a saddle, without changing their angles or their edge lengths. The surface is therefore cut into charts, patches of faces that are flattened
separately. The faces are first grouped by orientation, each group holding the faces whose normals lie within $40^{\circ}$ of a common direction. Each connected set of faces of the same group forms a chart. Each chart is then flattened with the
angle-based flattening method ABF++ \citep{Sheffer2005}. The method keeps the angles of the
flattened triangles as close as possible to their angles on the surface, while ensuring that the
triangles still fit together in the plane. Since the angles
are preserved, a small square of the UV map remains close to a square on the surface, and the detail
of the normal map is not stretched in one direction more than in another.

\begin{figure}[ht!]
\centering
\includegraphics[width=\columnwidth]{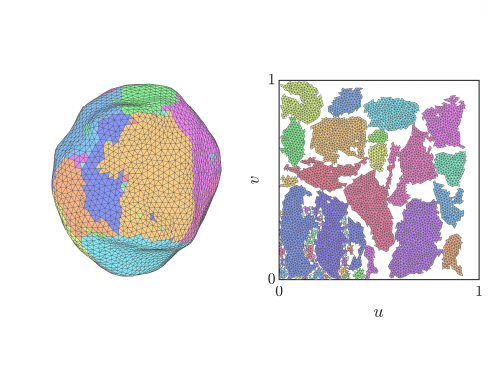}
\caption{UV parameterization of the Apophis base shape.
\label{fig:uv_charts}}
\end{figure}

The flattening preserves angles but not areas, so the charts come out at different scales. The
scales are equalized, so that a texel covers on average the same area on every chart, and the map
resolves the same detail over the whole body. The charts are then packed into the unit square with
rotations allowed, separated by a gutter of a few texels so that they do not bleed into each other
when the map is filtered. These steps are implemented in a custom pipeline, using the UV operators
of Blender \citepalias{Blender}. The parameterization is computed once on the remeshed base, and
every subdivision level inherits it. Figure~\ref{fig:uv_charts} shows the charts of the Apophis base shape, on
the surface and in the UV map. The base shape is divided into 96 charts, and the 20 largest cover 97\% of the surface. Most of the others consist of a single face, tilted relative to its neighbors, which therefore falls in a different group. The detail of the map is computed from the position of each texel on the surface, so it remains continuous across the boundaries of the charts.

\subsection{Surface Geometry} \label{subsec:surface_geometry}

The detail assigned to the mesh, at wavelengths $\lambda \geq \lambda_{\mathrm{mesh}}$
(Equation~\eqref{eq:bands}), is added to the remeshed base in two steps. The starting base mesh is
first refined to the subdivision level $n_s$, so that it can represent wavelengths down to
$\lambda_{\mathrm{mesh}}$ (Equation~\eqref{eq:subdiv_level}), and the refined mesh is then displaced by fractal noise that generates
this detail.

\subsubsection{Loop Subdivision} \label{subsubsec:loop}

\begin{figure}[ht!]
\centering
\includegraphics[width=\columnwidth]{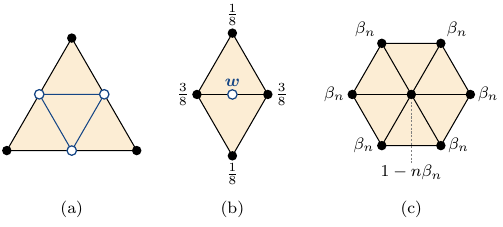}
\caption{Loop subdivision. (a) Split of one triangle. (b) Edge rule. (c) Vertex rule.
\label{fig:loop}}
\end{figure}

The refinement must add vertices without adding features of its own. A base shape is a
faceted approximation of the body, made of flat triangles that meet at sharp edges. A linear refinement, which splits the triangles in their own planes, would
keep these facets, and at close range their edges would appear in the image as artificial straight
features. Loop subdivision \citep{Loop1987} replaces them with a smooth surface. Each level splits
every triangle into four, by inserting a vertex on each edge and connecting the three new vertices
of each triangle. The positions of both the new and the existing vertices are then computed as
weighted averages of their neighbors. A new vertex on the edge between $\boldsymbol{v}_1$ and
$\boldsymbol{v}_2$, whose two adjacent triangles have opposite vertices $\boldsymbol{v}_3$ and
$\boldsymbol{v}_4$, is placed at
\begin{equation}
\boldsymbol{w} = \frac{3}{8} \left( \boldsymbol{v}_1 + \boldsymbol{v}_2 \right)
+ \frac{1}{8} \left( \boldsymbol{v}_3 + \boldsymbol{v}_4 \right) .
\label{eq:loop_edge}
\end{equation}
An existing vertex $\boldsymbol{v}$ with $n$ neighbors $\boldsymbol{v}_j$ ($n$ is its valence, the number
of edges meeting at the vertex) is moved to
\begin{equation}
\begin{aligned}
\boldsymbol{v}' &= \left( 1 - n \beta_n \right) \boldsymbol{v} + \beta_n \sum_{j=1}^{n} \boldsymbol{v}_j , \\
\beta_n &= \frac{1}{n} \left[ \frac{5}{8} - \left( \frac{3}{8} + \frac{1}{4}
\cos \frac{2 \pi}{n} \right)^2 \right] .
\end{aligned}
\label{eq:loop_vertex}
\end{equation}
Figure~\ref{fig:loop} shows the split of one triangle, with the new vertices drawn as open circles,
and the weights of both rules.

Since every vertex is averaged with its neighbors, the refined vertices do not stay on the base
mesh, but converge toward a smooth limit surface. Its normal varies continuously everywhere, so no
edge of the base mesh appears in the images. Its curvature is also continuous, except at the
vertices of the base mesh whose valence differs from six \citep{Loop1987}. Every vertex inserted by
the subdivision has valence six, so these exceptions remain isolated points whose number does not grow with the level. For example,
for the Apophis scene of Section~\ref{subsec:apophis}, the limit surface lies $0.15$~m RMS from the base mesh and encloses $0.17$\%
less volume.

\subsubsection{Fractal Detail} \label{subsubsec:fractal_detail}

The roughness of planetary surfaces is commonly described as self-affine. Such a surface looks
statistically the same at every scale once its heights are rescaled, and it appears steeper the
closer it is observed. The RMS height of a profile grows with its length as a power law, whose
exponent is the Hurst exponent $H$ \citep{ShepardCampbell1998}. The detail is generated as two
layers. The body-scale layer represents the global undulation of the body, and its longest
wavelength is a fixed fraction of the mean radius $\bar{R}$, so it scales with the size of the body.
The regolith layer represents the texture of the regolith and of the fragments on the surface, and
its longest wavelength is fixed in meters, since the processes that produce it do not scale with the
size of the body.

\begin{figure}[ht!]
\centering
\includegraphics[width=\columnwidth]{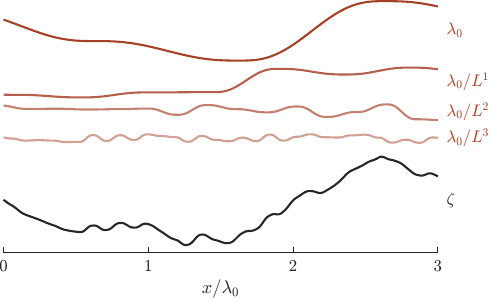}
\caption{Octaves of the regolith layer and their sum.
\label{fig:fbm_profile}}
\end{figure}

Each layer is modeled as fractional Brownian motion (fBm) \citep{Mandelbrot1968}, approximated by a
sum of noise octaves whose wavelength and amplitude decrease geometrically. Each octave is built
from a lattice noise $\xi$, which takes pseudo-random values in $[-1, 1]$ at the nodes of a lattice of unit spacing and
interpolates them inside each cell with a quintic smoothstep. The noise therefore varies over about
one cell. For octave $n$, $\xi$ is evaluated at the position $\boldsymbol{x}$ of each vertex in the
body-fixed frame, scaled by $L^n / \lambda_0$, so that its cells measure $\lambda_0 / L^n$ on the
surface. The fractal field of a layer of longest wavelength $\lambda_0$, with $N_{\mathrm{oct}}$
octaves, persistence $p$, and lacunarity $L$, is
\begin{equation}
\zeta(\boldsymbol{x}) = \frac{\sum_{n=0}^{N_{\mathrm{oct}}-1} p^n \, \xi\!\left( L^n \boldsymbol{x} / \lambda_0 \right)}
{\sum_{n=0}^{N_{\mathrm{oct}}-1} p^n} ,
\label{eq:fbm}
\end{equation}
so that octave $n$ has wavelength $\lambda_0 / L^n$ and relative amplitude $p^n$. The amplitude of
each octave is then proportional to its wavelength raised to the power $H = -\ln p / \ln L$, as for
a self-affine surface. Since $H < 1$, each octave is steeper than the previous one by a factor
$L^{1-H}$, and the slopes of the surface grow toward the finest scales.
Figure~\ref{fig:fbm_profile} shows the octaves of the regolith layer along a profile and their sum
$\zeta$.

A plain sum of octaves produces rounded, evenly spread undulations. The field is therefore shaped
by a profile $\Pi$ before it is applied. The signed profile
$\Pi(\zeta) = \mathrm{sign}(\zeta) \, |\zeta|^{m}$ sharpens peaks and pits without biasing the
surface, and the ridged profile $\Pi(\zeta) = 2 \, (1 - |\zeta|)^{m} - 1$ folds the field about
zero, which turns the zero crossings into sharp ridges and gives the surface a rubble-like texture.
The exponent $m$ sets the sharpness. The shaped field is then centered and scaled, so that over the
vertices its mean is zero and its RMS is $a \lambda_0$, where $a$ is the ratio of the RMS
displacement to the longest wavelength. Since the vertices sample the surface nearly uniformly, a
zero mean keeps the volume of the body nearly unchanged. Normalizing by the RMS makes the amplitude
independent of the vertex count.

\begin{figure}[ht!]
\centering
\includegraphics[width=\columnwidth]{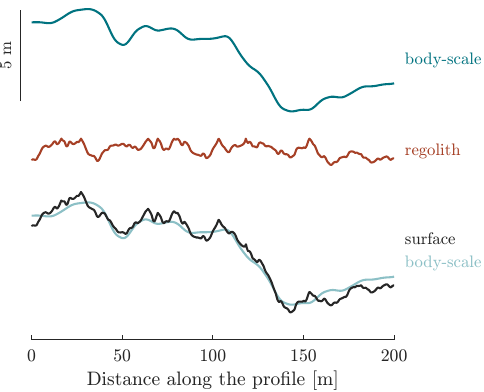}
\caption{Fractal layers along a surface profile.
\label{fig:fractal_layers}}
\end{figure}

\begin{figure}[ht!]
\centering
\includegraphics[width=\columnwidth]{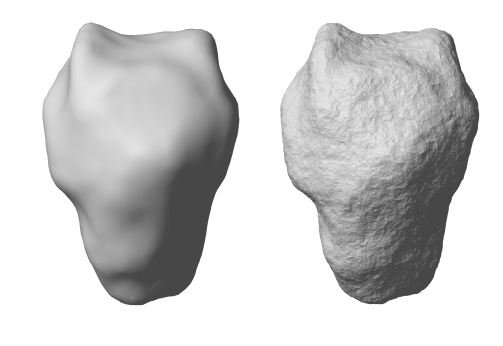}
\caption{Apophis base shape (left) and surface of the scene (right).
\label{fig:fractal_detail}}
\end{figure}

Both fields are evaluated at the vertex positions of the subdivided mesh, before any displacement.
The body-scale layer is applied first, by displacing each vertex along its normal. The regolith
layer then displaces each vertex along the normal of the displaced mesh, so it follows the
undulation of the body. Figure~\ref{fig:fractal_layers} shows the two layers along a profile of the
Apophis scene and the surface they produce, drawn over the body-scale layer to show that the
regolith follows its undulation. Since its field does not depend on the first
displacement, changing the body-scale layer does not move the features of the regolith.
Figure~\ref{fig:fractal_detail} shows the Apophis base shape before subdivision and the surface of
the scene after both layers are applied.

The mesh can hold only the octaves above $\lambda_{\mathrm{mesh}}$, so the number of octaves
$N_{\mathrm{oct}}$ of a layer is limited to
\begin{equation}
N_{\mathrm{oct}} \leq 1 + \left\lfloor \frac{\ln \left( \lambda_0 / \lambda_{\mathrm{mesh}} \right)}{\ln L} \right\rfloor .
\label{eq:octaves}
\end{equation}
The octaves of the regolith layer below $\lambda_{\mathrm{mesh}}$ are not discarded. The normal map
holds them instead, with the same persistence and lacunarity, from the first octave the mesh cannot
hold down to the last one above $\lambda_{\min}$. The amplitude of this first octave is the RMS
height it would add to the shaped layer if the mesh could hold it, so the spectrum of the detail has
no gap at the transition.

Table~\ref{tab:detail_parameters} lists the parameters of the two layers. These parameters are not
fitted to observations. They are chosen to give a plausible detail at both scales, with Hurst
exponents within the range reported for natural surfaces \citep{ShepardCampbell1998}, and with
explicit slopes well below the total roughness fitted to the targets (Section~\ref{sec:case_studies}). They
may be adjusted when the surface of a target is resolved.

\begin{deluxetable}{clcc}[ht!]
\tablecaption{Parameters of the fractal detail layers. \label{tab:detail_parameters}}
\tablehead{
\colhead{Symbol} & \colhead{Description} & \colhead{Body-Scale} & \colhead{Regolith}
}
\startdata
$\lambda_0$ & Longest wavelength & $0.55 \, \bar{R}$ & $18.25$~m \\
$a$ & RMS height over $\lambda_0$ & 0.0203 & 0.0197 \\
$N_{\mathrm{oct}}$ & Octaves & 4 & 3--4 \\
$p$ & Persistence & 0.55 & 0.52 \\
$L$ & Lacunarity & 2.0 & 2.2 \\
$H$ & Hurst exponent & 0.86 & 0.83 \\
$\Pi$ & Profile & signed & ridged \\
$m$ & Sharpness & 1.0 & 1.3 \\
\enddata
\end{deluxetable}

\subsection{Boulder Population} \label{subsec:boulders}

Boulders are discrete rocks that lie on the regolith, often in contact with one another. A
displacement along the normal cannot produce them, since it yields a single continuous surface,
without separate rocks or contacts between them. The boulders are therefore generated as separate
meshes placed on the surface. To give neighboring boulders natural contacts, they are generated in
clusters. A cluster is obtained by fracturing a block, a hypothetical parent rock, so its boulders
touch along common faces without intersecting, as the fragments of a common fracture. The population
is built in five steps.
\begin{enumerate}
\item The boulders are divided into size classes, from the smallest the camera resolves to the
largest the body can hold (Section~\ref{subsubsec:boulder_classes}).
\item The surface is divided into disjoint cells, one per block, so that the area covered by
boulders varies across the body (Section~\ref{subsubsec:boulder_allocation}).
\item The block of each cell is fractured into a cluster (Section~\ref{subsubsec:boulder_fracture}).
\item The clusters are seated on the terrain, and further passes of the same steps fill the ground
left between them (Section~\ref{subsubsec:boulder_seating}).
\item The largest boulders are rounded and roughened, so that they look like weathered rocks rather
than sharp polyhedra (Section~\ref{subsubsec:boulder_weathering}).
\end{enumerate}

\subsubsection{Size Classes} \label{subsubsec:boulder_classes}

The blocks are grouped into size classes, a discrete set of diameters $D_j$, so that the surface can
be allocated to one class at a time (Section~\ref{subsubsec:boulder_allocation}). Each class
contains blocks of a single diameter. Each block is fractured into $n_p$ boulders, with $n_p$ drawn uniformly from $\{1, \dots, n_{p,\max}\}$ for every cluster. The width
$d$ of a boulder is its longest axis seen along the surface normal, the size measured in boulder
counts.

The smallest diameter $D_{\min}$ is set by the camera, so that each boulder is still $n_b$ pixels
wide even when the block breaks into $n_{p,\max}$ boulders (Table~\ref{tab:plan_parameters}). The
largest is limited to a fraction $f_{\mathrm{top}}$ of the body diameter. Between the two, the
diameters are spaced by a constant ratio $\gamma$ starting from $D_{\min}$. The area reserved for
boulders is split among the classes. The share of each class is chosen so that the cumulative SFD
of the blocks follows a power law, $N(>D) \propto D^{-\alpha}$, the form commonly fitted to boulder
counts on small bodies \citep{Pajola2024}. The exponent $\alpha$ applies to the blocks before fracture, while the final SFD of the
boulders also depends on two later steps. First, the fracture breaks each block into
several boulders and leaves some cells empty (Section~\ref{subsubsec:boulder_fracture}).
Second, the fill passes add smaller boulders (Section~\ref{subsubsec:boulder_seating}).
The exponent $\alpha$ and the other parameters of the population are therefore adjusted
by iteration. Each iteration generates the scene and measures the SFD of its boulders,
until its slope matches that of the reference counts.

\subsubsection{Surface Allocation} \label{subsubsec:boulder_allocation}

Boulders are not spread evenly over small bodies, and their number density varies from one region
to another \citep{Michikami2021}. To produce boulder fields of different density, the surface is
first divided into $Z$ contiguous zones. Each zone grows from a seed face across shared edges. The
$Z$ seeds are drawn with probability proportional to face area, so that they are uniform over the
surface. All the zones grow at once, by a breadth-first search, so that each face joins the zone
whose seed it reaches in the fewest steps. Each zone is then given a
reserved fraction $f_z$, drawn uniformly from a set of values chosen for each body. That fraction of
the zone's area is reserved for boulders.

\begin{figure}[ht!]
\centering
\includegraphics[width=\columnwidth]{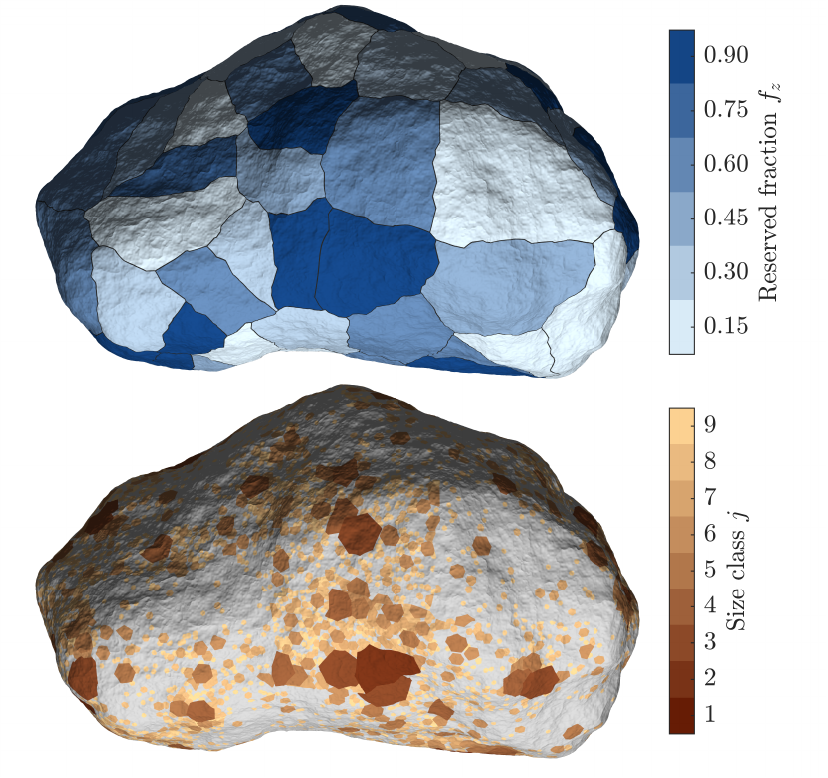}
\caption{Density zones (top) and allocation cells (bottom) of the Apophis scene.
\label{fig:surface_allocation}}
\end{figure}

To keep the clusters from overlapping, each cluster is assigned its own connected patch of the
surface within a zone. This patch is the allocation cell of the cluster, and no other cluster of the
same pass may use it. A cell grows from a seed face, drawn in the same way, by
flood fill across shared edges until its area reaches $\pi D_j^2 / 4$, the area of a disk with the diameter of the block. Since the
faces of the mesh differ in size, the growth stops at a given area rather than at a given number of
faces. Blocks of the same diameter therefore have cells of the same area wherever they lie. The cells of
the largest blocks are allocated first, since they need the largest free patches, and the smaller
cells fill the remaining gaps. Figure~\ref{fig:surface_allocation} shows the zones of the Apophis scene,
colored by their reserved fraction $f_z$, and the allocation cells of the first pass, colored by
the size class $j$ of their block, numbered from the largest.

\subsubsection{Fracture into Clusters} \label{subsubsec:boulder_fracture}

Each allocation cell receives one cluster, cut from its block. The boulders of the cluster must
look like the fragments of a broken rock, and neighboring boulders must touch along a common face,
without gaps or overlaps. Both requirements are met by a three-dimensional Voronoi tessellation, which divides
the block among random seeds, each cell holding the points closer to its seed than to any other.
The cells are convex, angular, and faceted, like the fragments of a brittle fracture, and
neighboring cells share their faces. The fragments are left in place, so neighboring boulders touch
along these faces.

\begin{figure}[ht!]
\centering
\includegraphics[width=\columnwidth]{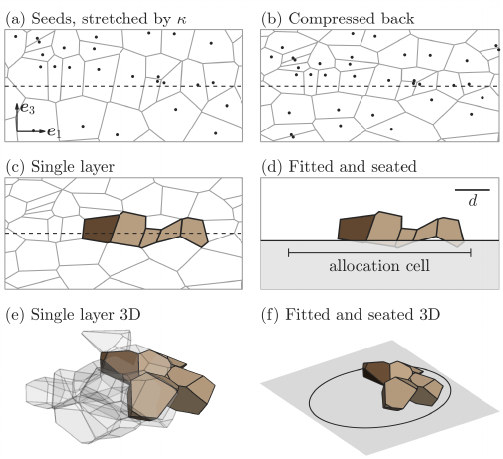}
\caption{Fracture of a block into a cluster. (a) Stretched tessellation. (b) Compressed
tessellation. (c) Single layer. (d) Fitted and seated cluster.
(e) Single layer in 3D. (f) Fitted and seated cluster in 3D. Dashed line: mid-plane. Darker
cell: starting cell of the layer. Ellipse: allocation cell.
\label{fig:cluster_fracture}}
\end{figure}

The cluster must cover its allocation cell and follow the orientation of the surface beneath it.
The tessellation is therefore built in a local frame of the allocation cell, centered on it, with its third
axis $\boldsymbol{e}_3$ along the mean normal of the cell and its first axis along the longest extent
of the cell on the surface. The footprint of the cluster follows the shape of the cell, elongated
up to an aspect ratio $q_{\max}$. Seeds are drawn in a box over this footprint, at a density that
makes the Voronoi cells $d$ wide on average. \citeauthor{Michikami2021} also find that the
boulders of small bodies resemble laboratory impact fragments in shape, with a short axis about
half of the long one, and that gravity tends to lay them with the short axis perpendicular to the
surface, although on bodies of low gravity, such as (25143) Itokawa, many do not lie flat. The cells must therefore be flattened along the
normal without breaking their contacts, which a rotation of each boulder after the fracture would
do. The seeds are instead drawn in a space stretched by a factor $\kappa$ along $\boldsymbol{e}_3$,
where the cells are equant, and the tessellation is compressed back afterwards. An affine map of a
tessellation is still a tessellation, so the cells remain free of gaps and overlaps. Each cell
keeps its width $d$ and comes out about $\kappa$ times wider than thick, with its short axis along
the surface normal. Figure~\ref{fig:cluster_fracture} shows the fracture on a vertical section and
in 3D, for a cell with the parameters of the Apophis scene.

The boulders of a cluster must lie side by side on the surface, in a single layer. The cluster
therefore grows from the cell closest to the mid-plane of the box, which is parallel to the surface,
and repeatedly adds the neighbor closest to that plane, until it holds $n_p$ cells. Growing over neighbors keeps the cluster connected, so
every boulder touches another (Figure~\ref{fig:cluster_fracture}c, e).

\begin{figure}[ht!]
\centering
\includegraphics[width=\columnwidth]{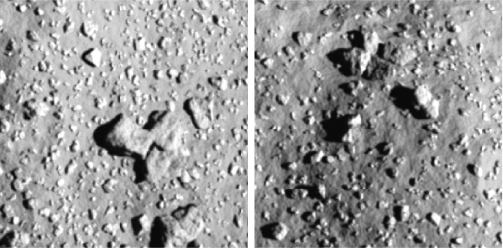}
\caption{Boulder clusters in rendered images.
\label{fig:boulder_clusters}}
\end{figure}

The cluster must stay inside its allocation cell, whose boundary is irregular. A cluster that
extends beyond the cell is scaled down about its center until it fits
(Figure~\ref{fig:cluster_fracture}d, f). The scaling is a
similarity, so the boulders keep their shapes and their contacts. A cell too ragged to hold its
cluster without strong shrinking is left empty, since scaling that far would produce boulders
below the size of their class. Each boulder is its Voronoi cell, triangulated as the convex hull of
the cell vertices. Figure~\ref{fig:boulder_clusters} shows clusters in rendered images, where the
fragments of each cluster touch along their shared faces.

\subsubsection{Seating and Gap Filling} \label{subsubsec:boulder_seating}

Each cluster is seated on the terrain as a rigid body, which keeps the contacts between its
boulders, with a fraction $f_b$ of the boulder thickness below the ground
(Figure~\ref{fig:cluster_fracture}d, f). Boulders that
the uneven terrain leaves with less than this fraction below the ground are then lowered one by one,
until they reach it. The ground under a boulder is taken as the median height of the surface beneath its
vertices. Unlike a mean, the median is not pulled up or down by an isolated pit or peak of the
terrain. The other boulders are not moved, so they
keep their shared faces.

Since the boulders of a cluster cover only part of its cell, the free ground is filled by further
passes. Each pass repeats the allocation, the fracture, and the seating on the faces not yet
covered by boulders. A face counts as covered when it lies under a boulder seen from above. Blocking
these faces rather than whole cells leaves free most of the ground inside the cells already
allocated. Each fill pass can drop the largest
classes, so that smaller boulders fill the remaining gaps. The passes reuse the density
zones, so the filling follows the same dense and sparse fields.

\subsubsection{Weathering} \label{subsubsec:boulder_weathering}

The convex hulls give each boulder the angular shape of a fragment, but their faces are perfectly
planar and their edges perfectly sharp. At close range, each face is shaded uniformly and each edge
appears as a straight line. The boulders are therefore rounded and roughened, in the classes
where the mesh can represent this detail. Note that the term weathering can refer both to the mechanical erosion of rocks and to the space weathering that alters their albedo and color. Here, it refers only to mechanical erosion, which rounds the edges of the boulders. The detail of a boulder of width $d$ starts at a wavelength
$\lambda_b = f_\lambda d$, where $f_\lambda$ is the ratio of the coarsest lump to the width of the
boulder. Following the band assignment of Equation~\eqref{eq:bands}, the detail belongs
to the mesh when $f_\lambda \, d \geq \lambda_{\mathrm{mesh}}$. The classes whose median width
meets this condition are weathered. The narrower boulders keep their original shape. As for the surface
detail finer than the mesh, their detail is carried only by a normal map, shared by all the boulders
(Section~\ref{subsubsec:boulder_map}).

\begin{figure}[ht!]
\centering
\includegraphics[width=\columnwidth]{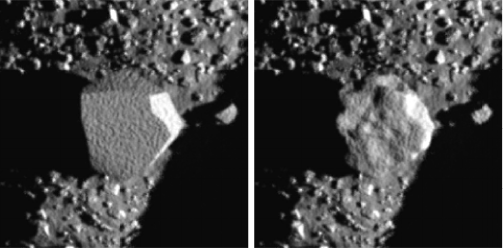}
\caption{Boulder without (left) and with (right) weathering.
\label{fig:boulder_weathering}}
\end{figure}

The long, thin triangles of the hull would fold over when displaced, so each weathered boulder is
first remeshed by projecting a geodesic sphere onto the hull. The sphere is fine enough to sample,
with $n_\lambda$ vertices, the shortest lump wavelength, set to $n_d$ pixels. The edges of the boulder are then
rounded by Laplacian smoothing, up to a radius $r = f_r \, d/2$. The
lumps are the fractal field of Equation~\eqref{eq:fbm} with $\lambda_0 = \lambda_b$, $a = a_b$, and the
persistence and lacunarity of the body-scale layer (Table~\ref{tab:detail_parameters}), sampled in
the frame of the cluster so that the common faces of its
boulders move together. Figure~\ref{fig:boulder_weathering} compares the largest boulder of a
rendered image before and after weathering. The rounding and the lumps replace the flat facets
and straight edges of the original boulder, and break up the shading. Table~\ref{tab:boulder_parameters}
lists the parameters of the boulder population common to all the scenes, and
Section~\ref{sec:case_studies} those set for each body. The parameters of
Table~\ref{tab:boulder_parameters} are not fitted to observations. The buried fraction $f_b$ is
about the depth that the roughness of the ground under a single boulder requires, so that the
boulder does not float above it. The finest lump $n_d$ is set in pixels, like the smallest boulder.
The other parameters are chosen to give plausible shapes.

\begin{deluxetable}{clc}[ht!]
\setlength{\tabcolsep}{2.5pt}
\tablecaption{Parameters of the boulder population common to all the scenes.
\label{tab:boulder_parameters}}
\tablehead{
\colhead{Symbol} & \colhead{Description} & \colhead{Value}
}
\startdata
$\gamma$ & Class ratio & $\sqrt{2}$ \\
$q_{\max}$ & Largest footprint aspect & 1.5 \\
$\kappa$ & Flattening & 1.7 \\
$f_b$ & Buried fraction of thickness & 0.20 \\
$f_\lambda$ & Coarsest lump over width & 0.40 \\
$a_b$ & RMS height over $\lambda_b$ & 0.10 \\
$f_r$ & Rounding radius over half-width & 0.10 \\
$n_d$ & Finest lump (px) & 5 \\
$g_b$ & Boulder over surface map detail & 1.5 \\
\enddata
\end{deluxetable}

\subsection{Normal Maps} \label{subsec:texture_maps}

The last band of the resolution plan, between $\lambda_{\mathrm{mesh}}$ and $\lambda_{\min}$, is too
fine for the mesh and is represented by normal maps (Section~\ref{subsubsec:three_bands}). Two maps
are baked, one for the surface and one shared by all the boulders. The normal stored in each texel is expressed in the
local orthonormal frame of the mesh, formed by the tangent, the bitangent, and the normal. The
tangent and the bitangent are derived from the UV coordinates. The map therefore perturbs the shading normal relative to the mesh, and follows
the surface wherever the mesh bends.

\subsubsection{Surface Map} \label{subsubsec:surface_map}

\begin{figure}[ht!]
\centering
\includegraphics[width=\columnwidth]{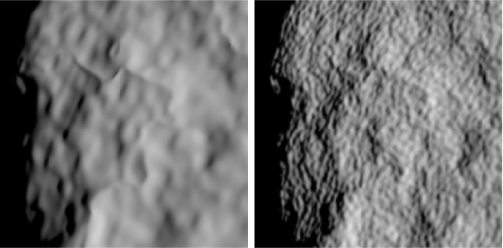}
\caption{Surface without (left) and with (right) the normal map.
\label{fig:normal_maps}}
\end{figure}

The texels of the surface map must be small enough to represent wavelengths down to $\lambda_{\min}$
over the whole body.
The map is a square of $N_{\mathrm{tex}} \times N_{\mathrm{tex}}$ texels laid over the UV
parameterization of Section~\ref{subsec:base_shape}. The charts cover the whole surface but not
the whole square. Their outlines are irregular and gutters separate them, so they fill only a
fraction $\eta$ of the texels (Figure~\ref{fig:uv_charts}). The area $A$ of the surface is
therefore spread over $\eta \, N_{\mathrm{tex}}^2$ texels, and a texel covers on average a square
of side
\begin{equation}
\Delta_{\mathrm{tex}} = \frac{1}{N_{\mathrm{tex}}} \sqrt{\frac{A}{\eta}} .
\label{eq:texel_size}
\end{equation}
The map size $N_{\mathrm{tex}}$ is the smallest power of two for which
$\Delta_{\mathrm{tex}} \leq n_{\mathrm{tex}} \, \mathrm{GSD}_{\min}$. As on the mesh, a wavelength
needs $n_\lambda$ samples, so the map holds wavelengths down to $n_\lambda \Delta_{\mathrm{tex}}$.
Choosing $n_\lambda \, n_{\mathrm{tex}} \leq n_{\min}$ therefore makes the map resolve finer than
the camera, and the band reaches the resolution limit. For the Apophis scene, the charts fill
$\eta = 0.61$ of the map, which gives $N_{\mathrm{tex}} = 8192$ and $\Delta_{\mathrm{tex}} = 0.093$~m ($0.44$~px).
Figure~\ref{fig:normal_maps} compares the same view of the surface rendered without and with the
map, which adds the shading of the detail finer than the mesh.

\subsubsection{Boulder Map} \label{subsubsec:boulder_map}

The boulders have no UV parameterization of their own, so they share a single map that covers a
square tile of detail, large enough to hold the widest boulder. The boulders are observed at the
same GSD as the surface, so the tile is sampled with texels of the same size as those of the
surface map. Each boulder is projected onto the tile in the frame of its cluster, each face along
the axis closest to its normal, so the detail keeps the same physical scale on every face. Each
boulder is placed at a different position in the tile, so neighboring boulders do not repeat the
same patch.

The boulder map represents the same band as the surface map, with the amplitude increased by a factor
$g_b$, since the rock is assumed to be rougher than the regolith at these scales.

 \section{Image Rendering} \label{sec:rendering}

This section describes how the images of the scene are rendered. The geometry of the scene
determines which parts of the surface are visible and which are in shadow. Their brightness in the
image depends on how the surface scatters sunlight, on the spectra of the Sun and the target, and on
the optics and the detector of the camera. The cameras of the case studies record RGB images through a Bayer filter, so every
image is rendered in these three channels. In this section, wavelength refers to light, not to the
spatial scales of Section~\ref{sec:methodology}.

The radiance that a point of the surface scatters toward the camera depends on the light it receives,
which other parts of the scene may block or reflect onto it. A path tracer computes this light
transport by following rays from the camera through the scene. In this work, the path tracer used
is Cycles, part of Blender \citepalias{Blender}. Cycles is open source, runs on the GPU, and is
used by most of the open tools described in Section~\ref{sec:related_work}. However, it has three main
limitations for this work.
\begin{enumerate}
\item It describes the light by only three color values, without the spectra of the Sun, the
target, and the detector.
\item Its camera records radiance and has no detector to convert it into a signal.
\item Its materials do not include the Hapke model. A reflectance model that Cycles lacks is
usually written as a shader in the Open Shading Language (OSL) \citep{Villa2023}. Cycles runs such
a shader only on the CPU \citepalias{BlenderManual}.
\end{enumerate}

To address these limitations, this work develops a spectral model and a camera model. It also
implements the Hapke model as a native material of Cycles, in a fork of Blender, so that it runs on
the GPU.

\begin{figure*}[ht!]
\centering
\includegraphics[width=\textwidth]{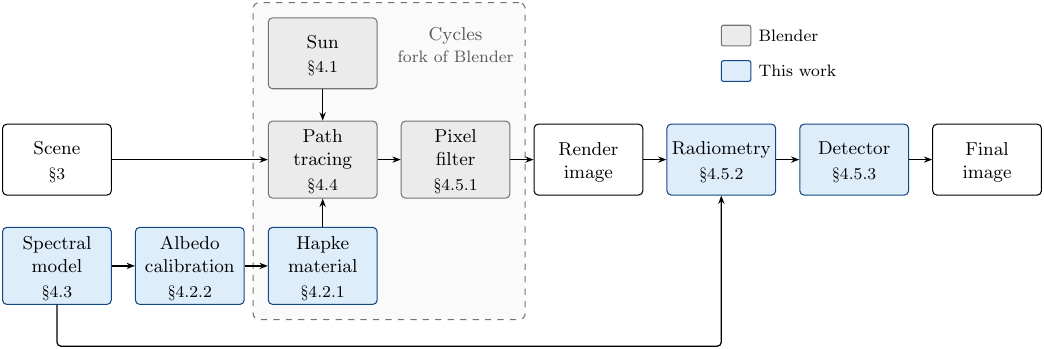}
\caption{Overview of the image rendering.
\label{fig:rendering_pipeline}}
\end{figure*}

The section follows the light from the Sun to the detector, in five steps
(Figure~\ref{fig:rendering_pipeline}).
\begin{enumerate}
\item The illumination sets the light that reaches the surface (Section~\ref{subsec:illumination}).
\item The photometric model sets the radiance that each point scatters toward the camera
(Section~\ref{subsec:photometric_model}).
\item The spectral model sets this radiance in each channel of the camera
(Section~\ref{subsec:spectral_model}).
\item Cycles traces the light through the scene (Section~\ref{subsec:light_transport}).
\item The camera model blurs the light inside the renderer, then converts the rendered image into
the digital numbers (DN) of the detector (Section~\ref{subsec:camera_model}).
\end{enumerate}

\subsection{Illumination} \label{subsec:illumination}

Two properties of the sunlight shape the images. First, the angular size of the solar disk sets how
sharp the shadow edges are. Second, the irradiance scales the radiance that the surface scatters.

\subsubsection{Solar Disk} \label{subsubsec:solar_disc}

The Sun is the only source of light. Across a scene a few kilometers wide, its direction changes by
about $10^{-8}$~rad, so it can be modeled as a distant source with a single direction. Its angular size,
however, cannot be neglected. A point source would cast shadows with sharp edges, whereas near the
edge of a real shadow a point of the surface sees only part of the solar disk, and the shadow fades
over a penumbra. Seen from a heliocentric distance $r_\odot$, the disk subtends the angle
\begin{equation}
\delta_\odot = 2 \arctan \left( \frac{R_\odot}{r_\odot} \right) ,
\label{eq:sun_angle}
\end{equation}
where $R_\odot$ is the solar radius, so $\delta_\odot = 0.53^{\circ}$ at 1~au. The Sun is modeled
with the sun light of Blender, a distant source whose angular diameter is set to $\delta_\odot$ at
the heliocentric distance of each frame. The penumbra has a
width of $2 d_{\mathrm{s}} \tan(\delta_\odot / 2)$ perpendicular to the sunlight, where $d_{\mathrm{s}}$ is the
distance from the edge that casts it. At 1~au this is about 9~mm for every meter of distance. The
shadow of a boulder therefore has a nearly sharp edge, whereas the shadow that one body of a binary
system casts on the other fades over several meters.

\begin{figure}[ht!]
\centering
\includegraphics[width=\columnwidth]{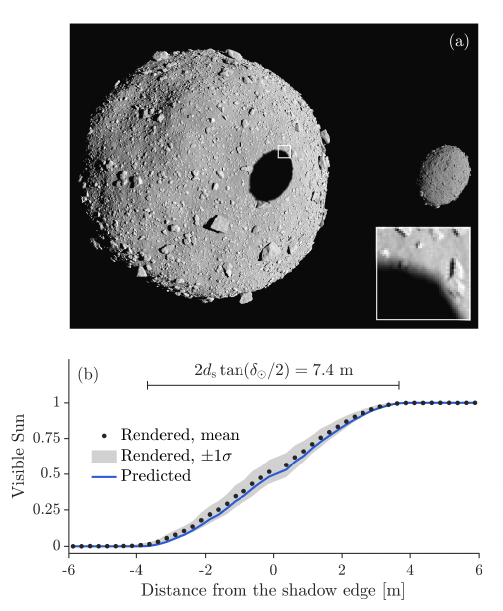}
\caption{Shadow of Dimorphos on Didymos. (a) Rendered frame with an enlarged detail. (b) Visible
Sun across the whole contour.
\label{fig:binary_shadow}}
\end{figure}

As a validation of the solar disk, Figure~\ref{fig:binary_shadow} shows the shadow of
Dimorphos on Didymos, seen from 5~km at $30^{\circ}$ phase. For this test, the scene is rendered without the light
that surfaces reflect onto one another, once with Dimorphos on the Sun line and once without it. The rendered shadow is the ratio of these
two frames. This ratio cancels the surface and leaves only the shadow of Dimorphos. At each point,
it gives the fraction of the solar disk that the point sees, from 1 in full sunlight to 0 in the
umbra. The predicted shadow is computed from the geometry alone, outside the renderer. The mesh of Dimorphos is projected onto a plane perpendicular
to the sunlight, which gives its silhouette as seen from the Sun. From a point at a distance
$d_{\mathrm{s}}$ behind Dimorphos, the solar disk projects onto this plane as a disk of radius
$d_{\mathrm{s}} \tan(\delta_\odot / 2)$. The fraction of the Sun that the point sees is the
fraction of this disk not covered by the silhouette. A single distance, $d_{\mathrm{s}} = 791$~m,
is used for the whole shadow contour, and the two shadows are compared at the same points of the
surface. The GSD on the shadow is $0.79$~m. The rendered shadow has an equivalent radius of
$87.0$~px against $87.3$~px for the predicted shadow, and their semi-axes agree within $0.3\%$.
Figure~\ref{fig:binary_shadow}(a) shows the frame after the camera model, with ideal optics, and its
inset is a zoom-in on the contour, showing the penumbra width. Figure~\ref{fig:binary_shadow}(b)
averages the rendered pixels along the whole contour in $0.25$~m intervals of distance from the
projected silhouette of Dimorphos. The mean (dots), with the standard deviation as a gray band,
follows the predicted shadow (blue line) across the predicted penumbra width of
$2 d_{\mathrm{s}} \tan(\delta_\odot / 2) = 7.4$~m.

\subsubsection{Radiance Factor} \label{subsubsec:radiance_factor}

Every frame is rendered as the ratio of the radiance $I$ scattered by the surface to the radiance
$F$ of a Lambertian surface illuminated by the Sun at normal incidence. This ratio $I/F$ is the
radiance factor \citep{Golish2021}. The sunlight has the irradiance $J$ on a surface at
normal incidence. Since it arrives on the actual surface at the incidence angle $i$, the
irradiance there is $J \cos i$. The radiance $I$ follows from the bidirectional reflectance distribution function
(BRDF) $f_{\mathrm{BRDF}}$, or from the bidirectional reflectance $r$ of \citet{Hapke2012}. A
Lambertian surface that reflects all the light it receives has $f_{\mathrm{BRDF}} = 1/\pi$.
Therefore
\begin{align}
I &= J \cos i \, f_{\mathrm{BRDF}} = J \, r(i, e, g) , \label{eq:radiance} \\
F &= J / \pi , \label{eq:lambert} \\
I/F &= \pi \, r(i, e, g) , \label{eq:radiance_factor}
\end{align}
where $e$ is the emission angle and $g$ the phase angle. The irradiance $J$ cancels in $I/F$, so a rendered frame does not depend on it. Its value, set
by the heliocentric distance, enters only in the camera model, which converts $I/F$ into the
electrons collected by each pixel. A rendered frame can therefore be converted for any exposure
time and detector setting without being rendered again.

Cycles computes the radiance of a surface lit by the sun light from its BRDF, as in
Equation~\eqref{eq:radiance}. If the sun light is given an irradiance $J = \pi$, then $F = 1$ by
Equation~\eqref{eq:lambert}, and the rendered radiance $I$ equals $I/F$. Cycles therefore produces
$I/F$ directly. These
relations hold at every wavelength, so the dependence of $r$ on wavelength is left implicit.

\subsection{Photometric Model} \label{subsec:photometric_model}

The radiance that a point of the surface scatters toward the camera depends on unresolved
properties of the surface. These include the scattering by individual regolith particles and the
roughness below the resolution limit. The photometric model represents them statistically, as a
function of the directions of the Sun and the camera.

\subsubsection{Reflectance Model} \label{subsubsec:hapke}

Disk-resolved photometry of asteroids is commonly fitted with the model of Hapke \citep{Li2015}.
With this model,
the parameters of a scene can be taken from a fit to the target or to an asteroid of the same type.
The Hapke model is an approximate analytic solution of the radiative transfer equation in a
particulate medium. Each point of the surface has the bidirectional reflectance
\begin{equation}
\begin{aligned}
r &= \Lambda \left\{ P(g) \left[ 1 + B_S(g) \right] + M \right\}
\left[ 1 + B_C(g) \right] S , \\
\Lambda &= K \, \frac{w}{4\pi} \, \frac{\mu_{0e}}{\mu_{0e} + \mu_e} ,
\end{aligned}
\label{eq:hapke}
\end{equation}
where $\Lambda$ collects the factors that scale all the scattered light. The effective cosines
$\mu_{0e}$ and $\mu_e$ replace $\cos i$ and $\cos e$ on a rough surface. On a smooth surface, they
are equal to $\cos i$ and $\cos e$. The effective cosines and the shadowing factor $S$ also depend
on the azimuth $\psi$ between the planes of incidence and emission.

The single-scattering albedo (SSA) $w$ is the fraction of the light intercepted by a particle that
the particle scatters rather than absorbs. It is assumed to be the only parameter that varies
with wavelength, so it alone sets the color of the surface. The ratio in $\Lambda$ is the Lommel-Seeliger law, which accounts for the
attenuation of the light on its way into the regolith and back out.

A particle does not scatter light equally in all directions. The phase function $P(g)$ describes
how the scattered light varies with the phase angle $g$. It equals 1 for a particle that scatters
isotropically. It is a double Henyey-Greenstein function \citep{Henyey1941,Hapke2012},
with an asymmetry $b$ and a partition $c$ between a backward and a forward lobe, where $c > 0$
favors backscattering. The fits adopted here use a single backward lobe, which corresponds to
$c = 1$.

Near opposition the brightness rises sharply, mainly because each particle hides its own shadow at
zero phase. The term $B_S$ represents this shadow hiding, with amplitude $B_{S0}$ and width $h_S$,
and it acts only on the light scattered once.

The term $M$ is the light scattered more than once inside the regolith. This light loses its
direction, so it is treated as isotropic, through the Ambartsumian-Chandrasekhar function. The term
makes $r$ non-linear in $w$. On Apophis it provides
about 5\% of the brightness of the disk at zero phase.

The model also includes two terms that the fits adopted in Section~\ref{sec:case_studies} do not
use. The term $B_C$ represents
coherent backscatter, a second opposition peak. Observations hardly separate this peak from shadow
hiding, so the fits describe the total opposition effect with $B_S$ alone
\citep{Kitazato2008,Buratti2024}, and $B_C$ is set to zero. The porosity factor $K$ accounts for the
packing of the particles. The fits omit it, so $K$ is set to 1.

The factor $S$ and the effective cosines are the correction for macroscopic roughness of
\citet{Hapke1984}. Unresolved facets with a Gaussian distribution of slopes and mean slope
$\bar{\theta}$ tilt the surface locally, which changes the angles at which the light reaches and
leaves it. The factor $S$ accounts for the shadows they cast on one another and for the
parts of the surface they hide from the observer, and it neglects the light scattered from one
facet to another. Here, $\bar{\theta}$ is not a fitted value but the residual of the roughness budget
(Equation~\eqref{eq:slope_budget}), so the correction represents only the detail that is neither in
the mesh nor in the normal maps.

The boulders may scatter light differently from the regolith, so each class of boulders can take its
own parameters.

\subsubsection{Albedo Calibration} \label{subsubsec:albedo_calibration}

The reflectance model of Section~\ref{subsubsec:hapke} takes the SSA as input, with one value $w_k$
for each channel $k$ of the camera. The problem is that observations cannot measure the SSA. They
usually measure the geometric albedo $p$, which is the brightness of the body at zero phase relative
to a Lambertian disk of the same cross section. Each $w_k$ must therefore be chosen so that the
model reproduces the geometric albedo $p_k$ of channel $k$, which Section~\ref{subsec:spectral_model}
derives from the measured albedo. This procedure is the albedo calibration.

The brightness at zero phase depends on $w$ through several terms of Equation~\eqref{eq:hapke}, so no
simple formula converts $p$ into $w$. If each particle scattered the light only once and equally in
all directions, the brightness at zero phase would be $I/F = w/8$, and even with $w = 1$ the
geometric albedo would reach only $0.125$. The targets of Section~\ref{sec:case_studies} are
brighter. Their brightness also comes from the backscattering
phase function, the opposition effect, and multiple scattering. The calibration is therefore solved
numerically, with the renderer itself.

The calibrated $w_k$ must depend only on the material, not on the shape of the body. The
calibration therefore renders a smooth sphere with the material of the scene. An orthographic
camera and a point Sun along its axis place every point of the disk at exactly zero phase. No
shadow is visible there, so $S = 1$, and the roughness $\bar{\theta}$ changes $p$ by less than
1\%. Each $w_k$ is found by bisection, until the disk-integrated brightness of the sphere matches
$p_k$.

\begin{figure}[ht!]
\centering
\includegraphics[width=\columnwidth]{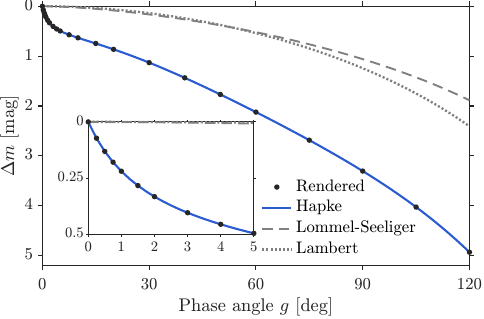}
\caption{Phase curve of the calibrated Apophis material.
\label{fig:phase_curve}}
\end{figure}

The calibration fixes only the brightness at zero phase. The same sphere rendered at increasing
phase gives the phase curve of the material (Figure~\ref{fig:phase_curve}), expressed as the magnitude $\Delta m$ by which the disk-integrated brightness of the sphere falls below the value at zero phase. This curve serves two
purposes. First, it verifies the renderer. The render agrees within $0.001$~mag with
Equation~\eqref{eq:hapke} integrated over the sphere without the renderer, at every phase up to
$120^{\circ}$. Second, it compares the Hapke model with two simpler laws, the Lommel-Seeliger and
Lambert laws. Scaled to the same brightness at zero phase, these laws reproduce neither the
opposition surge nor the decline with phase.

\subsection{Spectral Model} \label{subsec:spectral_model}

The calibration of Section~\ref{subsubsec:albedo_calibration} requires the geometric albedo $p_k$
of each channel of the camera. The albedo of a body, however, is usually measured in a single band,
the visual band $V$ near 550~nm. The spectral model transfers this albedo from the $V$ band to each
channel. The transfer depends on two spectra. The reflectance spectrum of the target gives how much
brighter or darker the surface is in each channel than in $V$. The response of each channel gives
the wavelengths over which this difference is averaged. The symbol $\lambda$ denotes the wavelength
of light, and a band a range of such wavelengths.

\begin{figure}[ht!]
\centering
\includegraphics[width=\columnwidth]{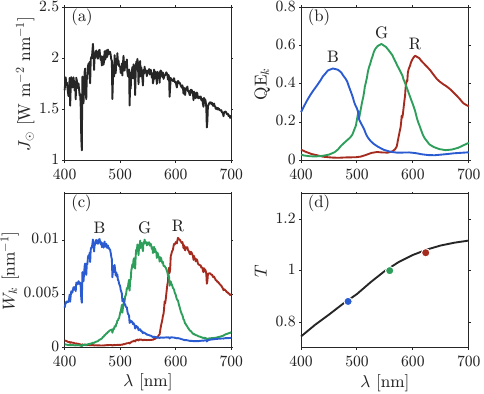}
\caption{Spectral model of the Apophis scene. (a) Solar spectral irradiance $J_\odot$
at 1~au. (b) Quantum efficiency $\mathrm{QE}_k$ of each channel. (c) Channel weights
$W_k$. (d) Reflectance template $T$ and channel averages $T_k$.
\label{fig:spectral_model}}
\end{figure}

The response of a channel is not the same at all wavelengths. The electrons it collects at a given
wavelength are proportional to the number of solar photons at that wavelength and to the quantum
efficiency (QE) of the channel, so channel $k$ is described by the normalized weight
\begin{equation}
W_k(\lambda) = \frac{\mathrm{QE}_k(\lambda) \, J_\odot(\lambda) \, \lambda}
{\int \mathrm{QE}_k(\lambda') \, J_\odot(\lambda') \, \lambda' \, d\lambda'} ,
\label{eq:band_weight}
\end{equation}
where $J_\odot$ is the spectral irradiance of the Sun, taken from the extraterrestrial spectrum of
ASTM G173 \citepalias{ASTMG173}, and the integral covers the window transmitted by the optics. The
factor $\lambda$ converts energy into photons. The full conversion also involves the Planck constant
and the speed of light. Their product cancels in the ratio, as does the transmittance of the optics,
which is taken as constant inside the window. Figure~\ref{fig:spectral_model} shows how the solar
spectrum at 1~au (a) and the QE curves of the detector of the case studies (b) combine into three
bands about 100~nm wide (c), through the weights of Equation~\eqref{eq:band_weight}.

The reflectance spectrum of the target enters as a template $T(\lambda)$ normalized at 550~nm, since
the geometric albedo sets its absolute level. The template is either a spectrum of the target itself
or the mean spectrum of its taxonomic class \citep{DeMeo2009}. The albedo is transferred to each
channel by the ratio of the template averaged over the channel and over the $V$ band,
\begin{equation}
p_k = p_V \, \frac{T_k}{T_V} , \qquad T_k = \int W_k(\lambda) \, T(\lambda) \, d\lambda ,
\label{eq:band_albedo}
\end{equation}
where $T_V$ is the template averaged over the $V$ band. Table~\ref{tab:spectral_bands} lists the resulting channels.

Equation~\eqref{eq:band_albedo} averages the template over the whole channel. A simpler choice would
read it at a single wavelength, the effective wavelength of the channel, which is the centroid of
$W_k$. The template is not linear across a channel about 100~nm wide, so its value at the effective
wavelength differs from $T_k$ by up to 1\%. The $I/F$ of the scene would be biased accordingly.
Figure~\ref{fig:spectral_model}(d) shows the template with these band averages, plotted as dots at
the effective wavelengths. The same weights also set the response of each channel in the camera
model (Section~\ref{subsec:camera_model}), so the spectra of the Sun and the detector enter the
image chain once, in a single consistent form.

\begin{deluxetable}{cccc}[ht!]
\setlength{\tabcolsep}{14pt}
\tablecaption{Spectral channels of the Apophis scene, for $p_V = 0.33$ and $T_V = 0.994$.
\label{tab:spectral_bands}}
\tablehead{
\colhead{Channel} & \colhead{$\lambda_{\mathrm{eff}}$ (nm)} & \colhead{$T_k$} & \colhead{$p_k$}
}
\startdata
R & 623 & 1.071 & 0.355 \\
G & 559 & 1.001 & 0.332 \\
B & 484 & 0.881 & 0.293 \\
\enddata
\end{deluxetable}

Note that one SSA per channel is an approximation. The camera averages $I/F$ over the band with the weights $W_k$, whereas the
render computes the $I/F$ of a single band-averaged $w$, and the two differ because $r$ is
non-linear in $w$. The difference is estimated outside the renderer, with Equation~\eqref{eq:hapke}.
Taking the template as the true spectrum, every wavelength receives its own $w$, and the weighted
average of the resulting $I/F$ is compared with the $I/F$ of the band-averaged $w$. In the Apophis
scene, the difference stays below $0.5$\% for direct light, both over the phase curve and over a grid of resolved
geometries. It reaches about 2\% for light that has bounced once, which is a small part of the image.

\subsection{Light Transport} \label{subsec:light_transport}

The Hapke material is native to Cycles, so it takes part in the whole light transport, for sunlight
as well as for light arriving from other surfaces.

Direct sunlight is computed with shadow rays cast toward random points of the solar disk of
Equation~\eqref{eq:sun_angle}. The shadows of the mesh and of the boulders, of the other body in a
binary system, and their penumbrae therefore follow from the geometry, with no further modeling.

The term $M$ of Equation~\eqref{eq:hapke} accounts for light scattered more than once, but only
inside the regolith. Between resolved surfaces, such as boulder sides and the surrounding terrain,
this light is traced by the renderer, so a sunlit surface illuminates the shadows it faces. The two act at different scales, so the same light is not counted twice.

\begin{figure}[ht!]
\centering
\includegraphics[width=\columnwidth]{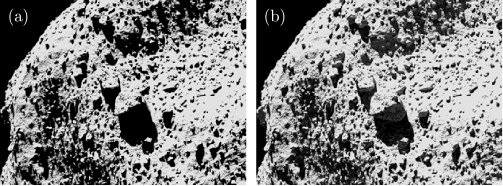}
\caption{Example scene with no bounce (a) and one bounce (b).
\label{fig:interreflection}}
\end{figure}

Bounced light matters mainly in the shadows, which would otherwise be black. In an example scene,
the first bounce adds $0.3$\% to the flux of the frame at $g = 30^{\circ}$ and $4.0$\% at
$g = 95^{\circ}$, as the shadows grow from 10\% to 45\% of the visible body. The brightest shadows
reach between 1\% and 18\% of the median $I/F$ of the lit surface. A second bounce adds less
than $0.2$\%, since the surface reflects at most 20\% of the light it receives, so one bounce is
used. Figure~\ref{fig:interreflection} shows a boulder at $g = 95^{\circ}$ with no bounce and with
one. Both frames share the same brightness scale, with a display gamma of 0.6 that brightens the
dark tones. The shadow is black in the first
frame, and in the second the face of the boulder appears, lit by the surrounding terrain.

Each pixel is sampled with 32 rays. Their average reduces the aliasing at the limbs and
the shadow edges, and the noise of the penumbrae and of the bounced light, which are computed from
random rays. Denoising and adaptive sampling are disabled, as they would alter the radiometry,
and the frames are stored as linear floating-point $I/F$.

\subsection{Camera Model} \label{subsec:camera_model}

Several effects separate the image recorded by a camera from the light that reaches it. The optics
blur the image, the finite area of each pixel smooths it further, and the detector adds noise and
saturates. The camera is modeled as an ideal pinhole, defined by the field of view and the principal
point, without lens distortion. The case studies use two cameras, the Milani NavCam for Didymos and
Dimorphos, and the camera of Farinella for Apophis. The camera of Farinella is modeled as the Milani
NavCam with a field of view of $32^{\circ} \times 24^{\circ}$, so the two share their detector and
their spectral window (Table~\ref{tab:camera_parameters}). Vignetting is not modeled, since the
flat-field correction of the Milani NavCam completely removes its 50\% drop in intensity toward the
edges \citep{Ferrari2026}. The frames therefore correspond to flat-corrected ones.

\subsubsection{Optics and Pixel} \label{subsubsec:optics_pixel}

Several sources blur the image, among them the optics, the finite area of each pixel, charge
diffusion in the detector, and pointing jitter. Each acts as a linear, shift-invariant filter on the
scene radiance. Such a blur keeps the mean brightness and reduces only the contrast of each spatial frequency
component of the image, by a factor that depends on its frequency $\nu$, in cycles per pixel. This reduction is described
by the modulation transfer function (MTF), the ratio of the image contrast to the scene contrast of
a sinusoidal pattern at frequency $\nu$. The MTF of the camera is the product of the MTFs of all
the sources. Two are modeled, the optics, described by their point spread function (PSF),
and the pixel. The others are approximately Gaussian. The product of Gaussian MTFs is a Gaussian MTF
whose variance is the sum of their variances, so these sources would only widen the PSF. They are
not included here. Modeling the PSF as a Gaussian of standard deviation $\sigma$,
in pixels, and the pixel as a square aperture of unit width \citep{Park1984},
\begin{equation}
\mathrm{MTF}(\nu) = \exp\left(-2\pi^2 \sigma^2 \nu^2\right)
\left| \frac{\sin(\pi \nu)}{\pi \nu} \right| .
\label{eq:mtf}
\end{equation}
Up to the Nyquist frequency $\nu = 1/2$, the MTF decreases with $\nu$, so the higher the frequency,
the less of its contrast survives in the image.

The blur cannot be applied to the frame after rendering, because of aliasing. The scene contains
detail finer than two pixels, such as the edges of shadows, boulders, and limbs. Sampled without
blur, this detail appears in the frame as false patterns at coarser scales. Once rendered,
these patterns cannot be distinguished from real detail at the same scale, so a blur of the frame
cannot remove them. In the camera, the optics and the pixel blur the light before it is sampled, so
this detail is almost entirely removed before sampling. Both sources are therefore applied before
sampling, through the pixel filter of Cycles. This pixel filter spreads the rays of each pixel
around its center, so their average gives the blurred light at that pixel. A single Gaussian filter
stands for both, with a width $\sigma_{\mathrm{eq}}$ that gives the same MTF at the Nyquist
frequency,
\begin{equation}
\exp\left( - \frac{\pi^2 \sigma_{\mathrm{eq}}^2}{2} \right) =
\frac{2}{\pi} \exp\left( - \frac{\pi^2 \sigma^2}{2} \right) .
\label{eq:equivalent_filter}
\end{equation}

\begin{figure*}[t!]
\centering
\includegraphics[width=\textwidth]{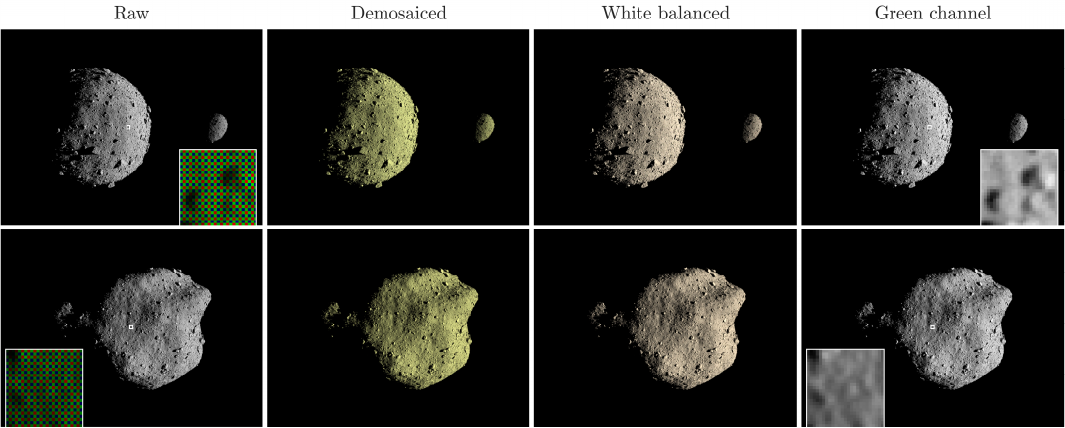}
\caption{Image chain of Didymos and Dimorphos (top) and Apophis (bottom).
\label{fig:image_chain}}
\end{figure*}

\subsubsection{Radiometry} \label{subsubsec:radiometry}

The noise and the saturation of a frame depend on the number of electrons each pixel collects. The
rendered $I/F$ is therefore converted into electrons, outside the renderer. The conversion uses the camera equation, so no
calibration constant is needed. A surface of radiance $I$ forms on the detector the irradiance
\begin{equation}
J_{\mathrm{det}} = \frac{\pi I \tau}{4 f_\#^2} ,
\label{eq:focal_irradiance}
\end{equation}
where $\tau$ is the transmission of the optics, averaged over the spectral window, and $f_\#$ their
f-number \citep{Fiete2010}. The factor $\pi$ cancels when $I$ is written in terms of $I/F$ with
Equation~\eqref{eq:lambert}. The number of electrons that a pixel of pitch $\mu_{\mathrm{px}}$
collects in channel $k$ during an exposure $t$ is then
\begin{equation}
\begin{aligned}
N_{\mathrm{e},k} &= (I/F)_k \, C_k \, t \left( \frac{1~\mathrm{au}}{r_\odot} \right)^2 , \\
C_k &= \frac{\mu_{\mathrm{px}}^2 \, \tau}{4 f_\#^2}
\int \mathrm{QE}_k(\lambda) \, J_\odot(\lambda) \, \frac{\lambda}{h c_0} \, d\lambda ,
\end{aligned}
\label{eq:camera_equation}
\end{equation}
where $J_\odot$ is the spectral irradiance of the Sun at 1~au, $h$ the Planck constant, and $c_0$
the speed of light. The last factor of $N_{\mathrm{e},k}$ moves the solar irradiance
to the heliocentric distance of the frame. The integral is proportional to the one that normalizes
the band weights of Equation~\eqref{eq:band_weight}. The constant $C_k$ differs between the channels,
so a gray surface in sunlight is not recorded as gray.

\subsubsection{Detector} \label{subsubsec:detector}

The detector is modeled in the order in which the signal passes through it. First, each pixel
sits under one filter of the Bayer array, so it keeps only one of the
three rendered channels. The charge it collects carries Poisson shot noise and is capped at the full-well
capacity. Dark current is neglected, since the dark frames show no significant increase with exposure
time \citep{Ferrari2026}. The readout amplifier then adds Gaussian read noise.
Finally, the analog-to-digital converter applies the gain and the bias and clips the result to its bit
depth. The output is the raw frame, with one digital number per pixel.
Table~\ref{tab:camera_parameters} lists the parameters.

On the ground, demosaicing interpolates the two missing channels at every pixel and rebuilds the
color. This color is greener than that of the target, because the camera responds most strongly in
the green channel. White balance removes this cast by dividing each channel by
$C_k / C_{\mathrm{G}}$, the response of the camera to a gray surface in sunlight relative to the
green channel. Figure~\ref{fig:image_chain} follows a frame of each case study through these stages
at $65^{\circ}$ phase, from 5~km for Didymos and Dimorphos and from 1.2~km for Apophis. The raw
frame holds no color, and its inset shows each pixel in the color of its filter. The stored frames are the raw frame and the green channel of the
demosaiced frame, whose inset shows the same pixels without the mosaic.

To compare the outputs of the image processing with the truth, each frame is stored with a depth map
and a boulder mask. The depth map gives the distance from the camera to the surface in every pixel,
and the mask labels every boulder. Each scene is also stored with a catalog of the sizes and
positions of its boulders.

\begin{deluxetable}{lc}[ht!]
\setlength{\tabcolsep}{22pt}
\tablecaption{Parameters of the Milani NavCam, shared by the camera of Farinella except for the field of view.
\label{tab:camera_parameters}}
\tablehead{
\colhead{Parameter} & \colhead{Value}
}
\startdata
Field of view, Milani (deg) & $19.72 \times 14.86$ \\
Field of view, Farinella (deg) & $32 \times 24$ \\
Image size (px) & $2048 \times 1536$ \\
Pixel pitch $\mu_{\mathrm{px}}$ (\micron) & 2.2 \\
F-number $f_\#$ & 2.8 \\
Transmission $\tau$ & 0.90 \\
PSF width $\sigma$ (px) & 1.0 \\
Spectral range (nm) & 400--700 \\
Full-well capacity (e$^-$) & 6300 \\
Gain (e$^-$~DN$^{-1}$) & 1.30 \\
Bit depth & 12 \\
Bias (DN) & 166.9 \\
Read noise (DN) & 0.6 \\
\enddata
\end{deluxetable}
 \section{Case Studies} \label{sec:case_studies}

\begin{figure}[ht!]
\centering
\includegraphics[width=\columnwidth]{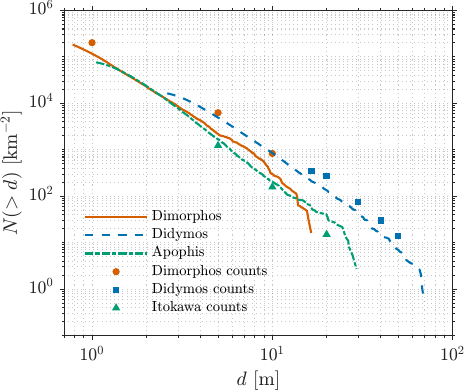}
\caption{Boulder size-frequency distribution of the three scenes, with the counts on
DART images of Didymos and Dimorphos and on Hayabusa images of Itokawa.
\label{fig:boulder_sfd}}
\end{figure}

\begin{figure*}[tb]
\centering
\includegraphics[width=\textwidth]{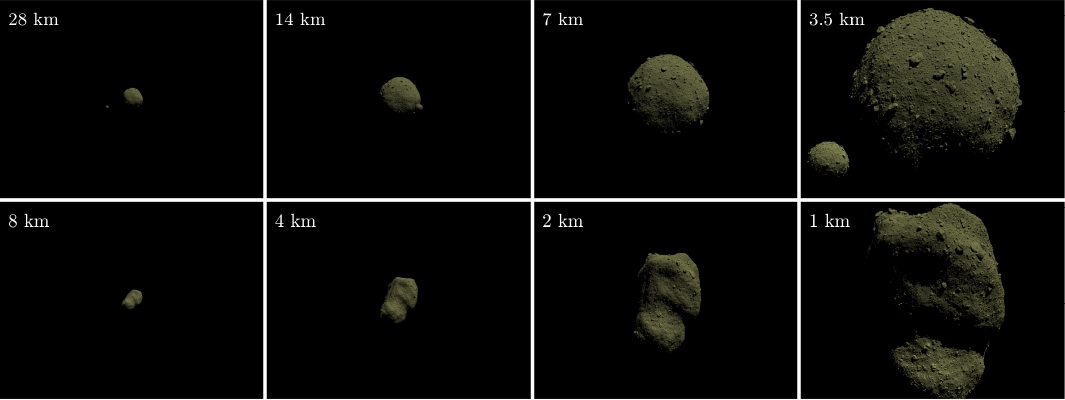}
\caption{Approach to Didymos and Dimorphos (top) and Apophis (bottom) at $60^{\circ}$ phase.
\label{fig:approach}}
\end{figure*}

\begin{figure*}[p!]
\centering
\includegraphics[width=\textwidth]{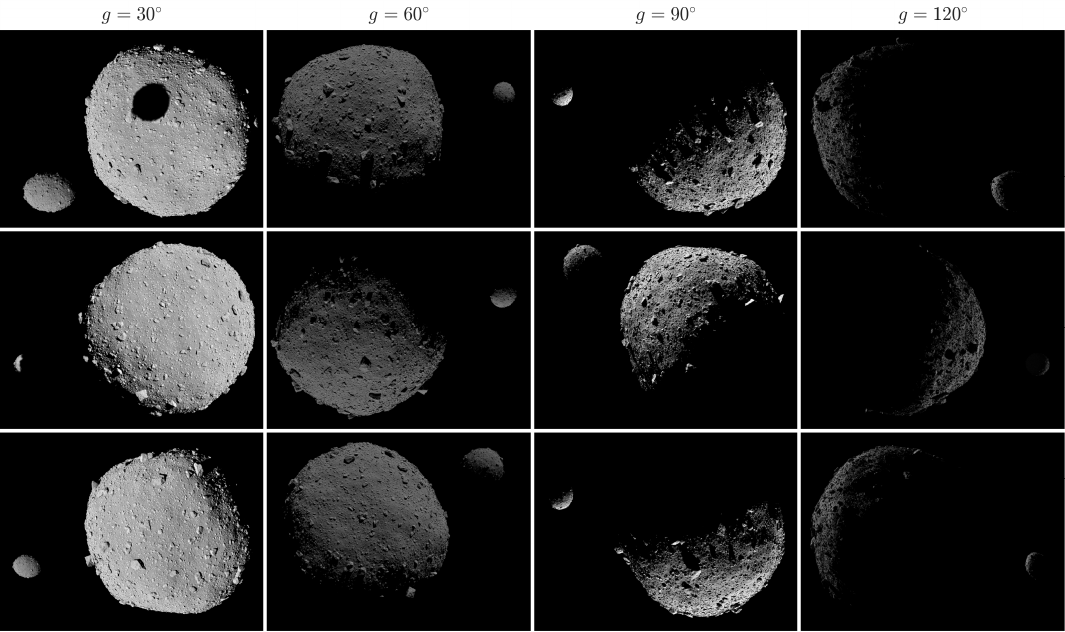}
\caption{Didymos and Dimorphos from $3.5$~km.
\label{fig:didymos_mosaic}}
\includegraphics[width=\textwidth]{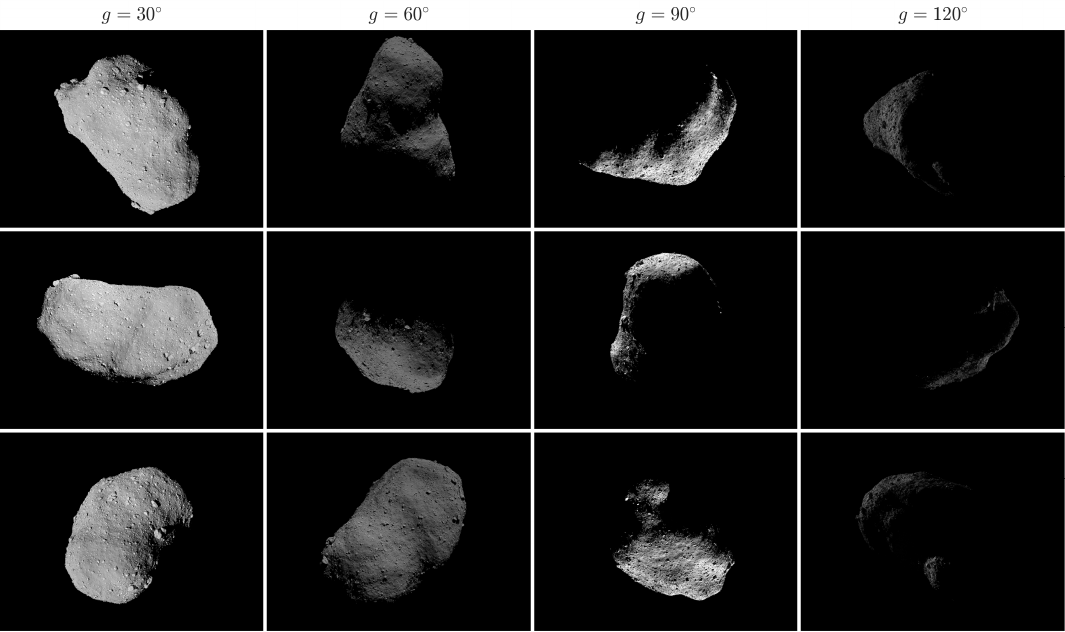}
\caption{Apophis from $1.2$~km.
\label{fig:apophis_mosaic}}
\end{figure*}

The methodology is applied to two systems, the binary asteroid Didymos and Dimorphos and the
near-Earth asteroid Apophis. DART counted the boulders on part of the surface of Didymos and
Dimorphos, so this system validates the methodology against parameters derived from DART observations. The surface of Apophis
has never been resolved, so its scene is a prediction. Figure~\ref{fig:boulder_sfd} compares the
generated boulders with published counts, and Figure~\ref{fig:approach} shows each system at
$60^{\circ}$ as the camera approaches, from several ranges down to the closest range of its scene.
Figures~\ref{fig:didymos_mosaic} and~\ref{fig:apophis_mosaic} show each scene across the range of
phase angles its camera will meet. The mosaics are rendered at a fixed range and at phase angles of
$30^{\circ}$, $60^{\circ}$, $90^{\circ}$, and $120^{\circ}$. The attitude of the body and the azimuth
of the Sun change in every frame, and in the binary system so does the position of Dimorphos, so each
frame shows a different side of the scene under a different illumination. The mosaics show the green
channel of each demosaiced frame.

A single exposure cannot cover this range of phase angles. The brightness of the Didymos material
falls by $3.7$~mag between $30^{\circ}$ and $120^{\circ}$, a factor of about 30, so an exposure
calibrated at low phase leaves the frames at high phase with little signal, and one calibrated at
high phase saturates the frames at low phase. Two exposure times are therefore used, an opposition exposure
up to $60^{\circ}$ and a terminator exposure from $60^{\circ}$ to $120^{\circ}$. They are calibrated
on the scene at $30^{\circ}$ and $90^{\circ}$ respectively, so that the 99th percentile of the lit
pixels reaches 90\% of saturation in the channel that fills first.

Table~\ref{tab:scenes} reports, for each body, the parameters of the methodology and the properties
of the resulting scene. The boulder parameters that differ between the bodies are tuned
so that the slope of the generated population follows the boulder counts of \citet{Pajola2024}, made on DART
images for Didymos and Dimorphos. Since no counts exist for Apophis, its parameters are tuned to the
counts on Itokawa reported in the same work.

Table~\ref{tab:hapke_parameters} lists the photometric parameters of both systems, with the
geometric albedos of \citet{Cellino2007} for Apophis and \citet{Hasselmann2024} for Didymos. Both
targets take the mean visible spectrum of the S class as their spectral template. In both, the
boulders differ from the regolith only in $w$, which is assumed to be 10 to 30\% higher, increasing
toward the smaller classes, while the mean $w$ of the surface stays at the calibrated value.

\begin{deluxetable}{lccc}[ht!]
\setlength{\tabcolsep}{2.5pt}
\tablecaption{Scenes of the case studies. \label{tab:scenes}}
\tablehead{
\colhead{Quantity} & \colhead{Didymos} & \colhead{Dimorphos} & \colhead{Apophis}
}
\startdata
Closest range $r_{\min}$ (km) & 3.5 & 1.0 & 1.0 \\
$\mathrm{GSD}_{\min}$ (m~px$^{-1}$) & 0.52 & 0.16 & 0.21 \\
Transition $\lambda_{\mathrm{mesh}}$ (m) & 3.66 & 1.09 & 1.48 \\
Base faces $N_0$ & 420 & 2346 & 8144 \\
Subdivision level $n_s$ & 7 & 5 & 5 \\
Surface faces ($10^{6}$) & 6.9 & 2.4 & 8.3 \\
Most boulders per block $n_{p,\max}$ & 4 & 2 & 4 \\
Largest block $f_{\mathrm{top}}$ & 0.15 & 0.20 & 0.20 \\
Block exponent $\alpha$ & 2.00 & 1.80 & 2.30 \\
Density zones $Z$ & 50 & 1 & 80 \\
Reserved fraction $f_z$ & 0.60--0.90 & 0.90 & 0.15--0.90 \\
Fill passes & 3 & 5 & 3 \\
Classes dropped per pass & 2, 2, 2 & 0 & 2, 2, 4 \\
Boulders & 36,044 & 15,706 & 31,535 \\
Rock cover (\%) & 31.1 & 29.7 & 21.1 \\
$\bar{\theta}_{\mathrm{mesh}}$ (deg) & 6.5 & 7.2 & 7.6 \\
$\bar{\theta}_{\mathrm{map}}$ (deg) & 5.2 & 8.9 & 5.9 \\
Residual $\bar{\theta}$ (deg) & 16.2 & 14.3 & 24.6 \\
OBJ file (GB) & 1.55 & 0.52 & 1.20 \\
Build time\tablenotemark{a} (s) & 195 & 111 & 164 \\
\enddata
\tablenotetext{a}{Measured on an Intel Core Ultra 9 275HX with 12 workers.}
\end{deluxetable}

\begin{deluxetable}{clcc}[ht!]
\setlength{\tabcolsep}{2.5pt}
\tablecaption{Parameters of the photometric model.
\label{tab:hapke_parameters}}
\tablehead{
\colhead{Symbol} & \colhead{Description} & \colhead{Apophis} & \colhead{Didymos,} \\
 & & & \colhead{Dimorphos}
}
\startdata
$b$ & Phase function asymmetry & 0.35 & 0.36 \\
$c$ & Phase function partition & 1 & 1 \\
$B_{S0}$ & Shadow-hiding amplitude & 0.87 & 0.97 \\
$h_S$ & Shadow-hiding width & 0.013 & 0.020 \\
$\bar{\theta}_{\mathrm{tot}}$ & Total roughness (deg) & 26 & 18 \\
$p_V$ & Visual geometric albedo & 0.33 & 0.15 \\
$w_{\mathrm{R}}$ & Mean SSA, red channel & 0.448 & 0.194 \\
$w_{\mathrm{G}}$ & Mean SSA, green channel & 0.421 & 0.181 \\
$w_{\mathrm{B}}$ & Mean SSA, blue channel & 0.374 & 0.160 \\
\nodata & Assumed boulder SSA factor & 1.10--1.30 & 1.10--1.30 \\
\enddata
\end{deluxetable}

\subsection{Didymos and Dimorphos} \label{subsec:didymos}

Milani will observe Didymos and Dimorphos with its NavCam (Table~\ref{tab:camera_parameters}).
The resolution of each scene is set by its closest range, $3.5$~km for Didymos and 1~km for
Dimorphos. Milani reaches these ranges as it descends toward the system in its final phase. The
photometric terms and
the total roughness of $18^{\circ}$ come from the fit to the binary system of \citet{Buratti2024},
made in the visible up to $76^{\circ}$ phase, whose opposition terms are S-type averages. The
mesh and the normal maps combine to $8.3^{\circ}$ on Didymos and $11.4^{\circ}$ on Dimorphos, which
leaves a residual $\bar{\theta}$ of $16.2^{\circ}$ and $14.3^{\circ}$ for the photometric model
(Equation~\eqref{eq:slope_budget}).

Figure~\ref{fig:didymos_mosaic} shows the system from $3.5$~km, with the two bodies at their true
separation of 1179~m. The opposition and terminator exposures calibrate to $1.38$ and $4.75$~ms.

The generated boulders are compared with the counts of \citet{Pajola2024} on DART images
(Figure~\ref{fig:boulder_sfd}), where each curve starts at the narrowest boulder of its scene. The
slopes are compared above the sizes from which the counts follow a power law, 5~m on Dimorphos and
$22.8$~m on Didymos. On Dimorphos, the cumulative slope is $2.56 \pm 0.22$ against the observed
$3.4 \pm 1.3$, and the largest boulder is $16.4$~m wide against 16~m. Between 5 and 10~m the scene
falls with an exponent of $2.92$, the same as the counts. On Didymos, the slope is $3.12 \pm 0.24$
against $3.6 \pm 0.7$, and the largest boulder is $69.6$~m wide against 93~m. The slopes therefore
agree within their uncertainties. This agreement shows that the methodology can reproduce the size
distribution of an observed boulder population by tuning a few parameters of the generation. The
densities stay below the counts, which refer to local study
areas rather than to the whole body.

\subsection{Apophis} \label{subsec:apophis}

The camera of Farinella will observe Apophis from a Sun-stabilized terminator orbit at a range of
about $1.2$~km \citep{Mondini2026}. The resolution of the scene is set by a closest range of 1~km,
which leaves a margin below this range. This is the scene followed
through Section~\ref{sec:methodology}.
No disk-resolved observation of Apophis exists, so its photometric terms come from the fit to
Itokawa of \citet{Kitazato2008}. Both asteroids have been interpreted as analogous to LL chondrites
\citep{Muller2014}. This fit was made in the near infrared and below $38^{\circ}$ phase, so its use
in the visible and at larger phase angles is an extrapolation. The mesh and the normal maps combine
to $9.6^{\circ}$, which leaves a residual $\bar{\theta}$ of $24.6^{\circ}$ out of the total roughness
of $26^{\circ}$.

Figure~\ref{fig:apophis_mosaic} shows the body from 1.2~km, the range of this orbit, where it stays
whole in the frame. Apophis is more than twice as bright as Didymos, and the opposition and terminator exposures
calibrate to $0.575$ and $2.08$~ms. At $30^{\circ}$ the boulders and the detail cover a nearly
complete disk, while at $90^{\circ}$ and $120^{\circ}$ the concavities of the body cast their own
shadows, which in some attitudes separate the lobes into distinct lit regions. Once the scene is
loaded, each frame of $2048 \times 1536$ pixels, with 32 samples per pixel and one bounce, takes
about $0.35$~s on an NVIDIA GeForce RTX 5070 Ti Laptop GPU. In the approach of
Figure~\ref{fig:approach}, the time per frame grows from $0.19$~s at 4~km to $0.48$~s at 1~km, as
the body fills more of the frame.

The boulder population of Apophis is tuned to the cumulative slope of Itokawa, $3.05 \pm 0.14$
above 5~m \citep{Pajola2024}. The generated scene reaches $3.11 \pm 0.13$, within this uncertainty,
which shows that the generation can be tuned to a target slope. The scene holds 1689 boulders per
km$^2$, against 1234 on Itokawa (Figure~\ref{fig:boulder_sfd}).
The largest boulder is $29.3$~m wide, about 9\% of the mean diameter of the body.
 \section{Conclusions} \label{sec:conclusions}

The algorithms that process the images of a small-body mission must be designed and tested before
the surface of the target is resolved. Synthetic images can serve this purpose only if the scene reproduces
the roughness and the boulders of the surface down to the finest scale the camera resolves at
closest approach. The radiance factor of each frame must also follow a photometric model
fitted to the target or to an analog. This radiance factor must then be converted into the digital
numbers of the detector, with their noise and saturation. This
work presented a methodology that builds such scenes from the coarse shape model of the target and
renders their images. It was applied to Didymos and Dimorphos, as planned to be observed by Hera's Milani, and to
Apophis, as planned to be observed by RAMSES' Farinella.

The generation of the surface starts from the parameters of the camera and of its trajectory. These
parameters set the balance between the accuracy of the surface model and the cost of building and
rendering it. The closest approach fixes
the finest scale worth generating. Each scale is then represented in the cheapest form that
reproduces its effect on the image, either the mesh, a normal map, or the macroscopic roughness of
the photometric model. Each of the three contributes a share
of the total roughness fitted to the target. The photometric model adds only the roughness
missing from the mesh and the normal maps. For Apophis observed from 1~km, modeling the
surface down to the resolution limit in the mesh alone would require an OBJ file of about 9.8~GB.
Assigning the finest detail to the normal map instead reduces the surface mesh of the scene to 0.61~GB. The scenes thus hold all the detail the camera
resolves while remaining light enough to build and render.

Boulders are challenging to generate procedurally. Their shapes must look weathered, and their sizes and
density must follow the observed distributions. They must also touch one another without
intersecting and rest on the terrain without floating, since both produce artifacts in the images.
The proposed solution is to generate the boulders in clusters, each obtained by fracturing a block. As a
result, the boulders of each cluster touch along common faces without intersecting. Each cluster is
then seated partly below the ground, so that it does not float.
The population extends down to the smallest boulder the camera resolves, with tens of thousands of
boulders in each scene. On Didymos and
Dimorphos, which serve as a validation test case, the slopes of the generated size distributions agree with those
reported in the literature. The population of Apophis, generated with Itokawa as an analog,
matches the slope of Itokawa within its uncertainty. The methodology can therefore reproduce an
observed boulder population by tuning a few parameters.

Most open tools render with Cycles, which describes the light by three color values, without the
spectra of the Sun, the target, and the detector. Its camera records radiance without converting it
into a signal, and the Hapke model can be added only as a shader that runs on the CPU. The proposed
solution is physically based, spectral rendering. The Hapke model is implemented as a native
material of Cycles, so that it runs on the GPU. The spectral model sets the radiance factor in each
channel of the camera from the spectra of the Sun, the target, and the detector, and the camera
model converts it into digital numbers.

Observations measure the geometric albedo, whereas the Hapke model takes the
single-scattering albedo, and no closed formula relates the two. The single-scattering albedo is
therefore calibrated in each channel with the renderer itself, so the rendered material produces the
observed geometric albedo. The blur of the optics and of the pixel is applied before sampling,
which suppresses aliasing. The radiance factor is then converted into electrons with the camera
equation, and the noise and the saturation of the detector are added. This conversion is made
outside the renderer, so a rendered frame can be converted for any exposure time without being
rendered again.

The rendering was validated in two tests against predictions computed without the renderer. First,
the rendered shadow of Dimorphos on Didymos, penumbra included, agrees with the shadow predicted
from the geometry and the angular size of the Sun. Second, the rendered phase curve agrees with the Hapke model integrated over
the sphere.

Both the generation and the rendering are fast. Each scene is generated procedurally in 2 to 3
minutes on a laptop CPU, and a frame of $2048 \times 1536$ pixels is rendered in 0.2 to 0.5~s on a laptop GPU.

The methodology may generate images for any geometry and illumination a mission plans. Each image
comes with an exact ground truth, made of the pose of the camera, the depth map, the mesh, and the
catalog and the masks of the boulders. These images may therefore be used to validate science
and navigation algorithms. For example, the counting and the segmentation of boulders may
be evaluated against the masks, without manual labeling. The depth map gives the surface point seen
by every pixel, so feature-based navigation may be evaluated against the true correspondences
between frames. The
frames are also stored raw, before demosaicing, so the image processing may be tested from
demosaicing onward. Since the scenes are procedural and fast to render, they may be generated again
with other detail, boulder densities, or photometric terms, to test image processing across the
surfaces the target could plausibly have.

Five datasets of 500 frames each, rendered
from the scenes of Section~\ref{sec:case_studies} with random poses and along the trajectories of
Milani and Farinella, are publicly available with their depth maps and the masks of the bodies, of
the boulders, and of the illuminated surface \citep{Mondini2026Zenodo}.

\begin{acknowledgments}
Part of the work described in this paper is part of the RCS-1 Phases A/B/C study, which has been
funded by the European Space Agency (ESA) under ESA contract No.~4000147437/25/NL/RK.
\end{acknowledgments}

\clearpage
\bibliography{main}{}
\bibliographystyle{aasjournalv7}

\end{document}